\documentclass[aps,prd,reprint,floatfix, showpacs,showkeys,superscriptaddress,preprintnumbers,nofootinbib]{revtex4-2}
\usepackage{amsmath,amssymb,bm,mathrsfs}
\usepackage{url}
\usepackage{graphicx}
\usepackage{xcolor}
\usepackage{mathtools}
\usepackage{lipsum}% 
\usepackage[hidelinks,hypertexnames=false]{hyperref}
\usepackage{ulem}
\usepackage{float}
\usepackage{booktabs}
\usepackage{threeparttable}
\usepackage{amsmath,graphicx,tikz}
\usetikzlibrary{arrows.meta,calc}

\newif\ifreview
\reviewtrue
\definecolor{editorialgreen}{RGB}{0,107,56}

\newcommand{\Mcut}{M_{\rm cut}}

\newcommand{\Vnotecontext}{}
\newcommand{\Vnote}[2]{\begingroup
  \if\relax\detokenize{#1}\relax\else\def\Vnotecontext{\textit{(#1)}\enspace}\fi
  #2\endgroup}
\newcommand{\Veqrefs}{%
  \expandafter\def\csname oldeq@eq:latecc\endcsname{17}%
  \expandafter\def\csname oldeq@eq:decayRate\endcsname{20}%
  \expandafter\def\csname oldeq@eq:eps\endcsname{26}%
  \renewcommand{\eqref}[1]{(\csname oldeq@##1\endcsname\ in V5)}}

\makeatletter
\DeclareRobustCommand{\AuditMark}[2]{\begingroup
  \def\NAT@cmprs{\z@}%
  \@for\auditkey:=#1\do{\expandafter\def\csname auditloc@\auditkey\endcsname{1}}%
  \def\citenumfont##1{\ifcsname auditloc@\@citeb\endcsname\textcolor{red}{##1}\else##1\fi}%
  #2\endgroup}

\makeatother
\expandafter\def\csname auditbib@Cirigliano:2006dg\endcsname{1}
\expandafter\def\csname auditbib@Dvali:2003br\endcsname{1}
\expandafter\def\csname auditbib@Dvali:2004tma\endcsname{1}
\expandafter\def\csname auditbib@Gibbons:1976ue\endcsname{1}
\expandafter\def\csname auditbib@Guth:1982pn\endcsname{1}
\expandafter\def\csname auditbib@Kirkpatrick:1973ni\endcsname{1}
\expandafter\def\csname auditbib@Weinberg:1975gm\endcsname{1}

\begin{document}

\title{Small Weak Scale, Longevity of the Universe,\\ and Emergent 3-Form Global Symmetry}

\author{Yu Cheng}
\email{chengyu059@uchicago.edu}
\affiliation{Department of Physics, Enrico Fermi Institute, Leinweber Institute for Theoretical Physics, Kavli Institute for Cosmological Physics, University of Chicago, Chicago, IL 60637, USA}
\affiliation{Department of Physics, Korea Advanced Institute of Science and Technology (KAIST), Daejeon 34141, South Korea}

\author{Sungwoo Hong}
\email{sungwooh@kaist.ac.kr}
\affiliation{Department of Physics, Korea Advanced Institute of Science and Technology (KAIST), Daejeon 34141, South Korea}

\author{Lian-Tao Wang}
\email{liantaow@uchicago.edu}
\affiliation{Department of Physics, Enrico Fermi Institute, Leinweber Institute for Theoretical Physics, Kavli Institute for Cosmological Physics, University of Chicago, Chicago, IL 60637, USA}

\begin{abstract}
Could the smallness of the weak scale and the longevity of our Universe have a common dynamical origin? We propose a mechanism in which the Higgs field controls the pace of its own relaxation. We couple the Higgs field to a four-form flux that can decrease through the nucleation of charged membranes. The flux determines the Higgs vacuum expectation value (VEV), which in turn sets the charge of the next membrane. We will refer to the Higgs VEV as the weak scale even though it can be very different from its Standard Model value in the early universe. When the weak scale is large, a single nucleation can lower it by orders of magnitude. As the weak scale falls, however, each transition releases less energy per unit volume, while the membrane tension remains unchanged. Nucleating the next membrane can then become exponentially unlikely. In the simplest realization, this self-adjusting evolution drives the weak scale toward zero, where the membrane charge vanishes and a three-form global symmetry can emerge. The weak scale we observe today can thus be a transient value and yet persist for billions of years. 
\end{abstract}
\maketitle

\section{Introduction}\label{sec:intro}

Few questions in particle physics are as intriguing as the hierarchy problem, which remains unanswered. 
Why is the weak scale so small? Perhaps it requires the addition of some heavy particle to the Standard Model (SM) which couples to the Higgs.
As we increase its mass, direct evidence for its existence becomes ever harder to come by.
Yet its contribution to the Higgs mass squared can grow as the square of its mass.
The principle of naturalness thus turns a measurement at the weak scale into a sharp question about physics at energies far beyond our experimental reach~\cite{tHooft:1979rat,Giudice:2008bi}.

For nearly half a century, attempts to answer this question have repeatedly led us to reconsider what the elementary constituents of nature might be, and even how many dimensions they inhabit.
Supersymmetry relates the quantum corrections from bosons and fermions, motivating the minimal supersymmetric extension of the SM~\cite{Dimopoulos:1981zb,Martin:1997ns}.
The success of dimensional transmutation in explaining the origin of the QCD scale inspired technicolor~\cite{Weinberg:1975gm,Susskind:1978ms}, while the lightness of the pion suggested that the Higgs itself might be a composite pseudo-Nambu--Goldstone boson~\cite{Kaplan:1983fs,Agashe:2004rs}.
Theories with large or warped extra dimensions offered a geometric origin for the hierarchy~\cite{Arkani-Hamed:1998jmv,Randall:1999ee}.
Remarkably, the AdS/CFT correspondence revealed a close connection between the warped geometry and Higgs compositeness~\cite{Maldacena:1997re,MaldacenaVerlindeWitten:RS, Arkani-Hamed:2000ijo, Agashe:2004rs}.
Along the way, these ideas have inspired new experimental searches and yielded candidates for dark matter and mechanisms for baryogenesis. 

A particularly enduring insight of the naturalness principle is that a small parameter may be understood by asking what symmetry the theory would acquire if that parameter vanished~\cite{tHooft:1979rat}.
The development of generalized global symmetries~\cite{Gaiotto:2014kfa,Brennan:2023mmt,Bhardwaj:2023kri,Shao:2023gho} has given this familiar question new answers.
In particular, a non-invertible symmetry can forbid a coupling to all orders in perturbation theory and allow it to arise through exponentially small nonperturbative effects~\cite{Choi:2022jqy,Cordova:2022ieu}.
This observation has opened up new approaches to neutrino masses~\cite{Cordova:2022fhg,Hong:DiracNeutrino} and the strong $CP$ problem~\cite{Cordova:2024ypu}, with related developments in axion physics and the domain wall problem~\cite{Choi:2023pdp,Cordova:2023her,Hong:2025qbw,Choi:2026oqz}, two-Higgs-doublet models~\cite{Delgado:2024pcv} and color-flavor unification~\cite{Delgado:2026lwj}.

There is another striking hierarchy in nature.
Measured in the microscopic units of particle physics, the observable Universe is extraordinarily large and old~\cite{Planck:2018vyg}.
What could this have to do with the smallness of the weak scale?
The connection becomes particularly intriguing once we entertain the possibility, exemplified by the relaxion~\cite{Graham:2015cka}, that the weak scale has evolved over the history of the Universe. 
Throughout this work, we use the terms ``weak scale'' and ``Higgs vev'' interchangeably,
with the understanding that the weak scale $v$ evolves over the cosmological history and can differ substantially from its observed value $v_{\rm ew}$ in the early Universe.
If the dynamics was efficient enough to lower the weak scale by many orders of magnitude, why has it subsequently left the masses of elementary particles essentially unchanged for so long?

In this work we explore the possibility that the answer lies in the very smallness of the weak scale itself.
We couple the Higgs field to a four-form field strength whose flux can be discharged by the nucleation of membranes charged under a three-form gauge field~\cite{Brown:1987dd,Brown:1988kg}.
The crucial ingredient is that the membrane charge depends on the Higgs vacuum expectation value (vev) $v$.
In our simplest realization, the charge is proportional to $v^2$.
Each discharge lowers the Higgs vev and thereby reduces the amount of flux that will be discharged in the next transition.
A remarkable feature of this mechanism is that the Higgs vev controls the dynamics of its own relaxation.

The idea of relaxing the vacuum energy through successive tunneling
events dates back to Abbott's proposal for a scalar field with a
series of metastable minima~\cite{Abbott:1984qf}.
Brown and Teitelboim showed that the nucleation of membranes charged
under a three-form gauge field can lower the vacuum energy by
discharging a four-form flux~\cite{Brown:1987dd,Brown:1988kg}.
A recurring challenge is to reconcile rapid relaxation at early
times with the longevity of the resulting
vacuum~\cite{Feng:2000if,Garriga:2003gv,Kaloper:2023xfl}.
When the four-form couples to $|H|^2$, each discharge also shifts
the Higgs mass parameter by an amount proportional to the membrane
charge~\cite{Giudice:2019iwl,Kaloper:2019xfj,Lee:2019efp}.
Dvali and Vilenkin showed how a field-dependent charge that vanishes
at an attractor can lead to an accumulation of vacua near a small
weak scale~\cite{Dvali:2003br,Dvali:2004tma}.
As Dvali also emphasized, the small energy splittings between
neighboring vacua near the attractor suppress tunneling at zero
temperature~\cite{Dvali:2019mhn}.
Here we ask whether the Higgs dependence of the membrane charge
can reconcile these two time scales within a single Hubble patch.
With the membrane tension held fixed, can a few rapid discharges
lower the weak scale by many orders of magnitude and thereby make
the next discharge exponentially unlikely?

To appreciate the physical consequence, consider what it takes to nucleate the next membrane.
At fixed tension, the cost of creating a membrane of a given size stays the same throughout the evolution. The nucleation of a membrane lowers the vacuum energy density in its interior. The energy released by this reduction compensates for the energy cost of creating the membrane. With each successive discharge, however, the difference in vacuum energy density across the membrane decreases, making further nucleation increasingly difficult.
The same evolution that brings the weak scale down can therefore make the resulting vacuum increasingly long-lived.
Moreover, the membrane charge controls the explicit breaking of an electric three-form global symmetry.
Here the approach to a point of enhanced symmetry has a simple physical interpretation.
Each time a membrane changes the flux, it weakens the very interaction that made the change possible.

The tendency of vacua to accumulate near a zero of the membrane charge has motivated a statistical explanation of the hierarchy~\cite{Dvali:2003br,Dvali:2004tma,Dvali:2019mhn}.
Our interest here is in the history of a single Hubble patch.
How many of these vacua can it traverse, and how long does it spend in each of them?
A patch that remains empty for billions of years would, of course, tell us little about the longevity of our Universe~\cite{Giudice:2019iwl}.
We therefore consider a history in which inflation stretches a region with a small weak scale to encompass our observable Universe, and the subsequent decay of the inflaton populates the SM thermal bath.

We introduce the model in Sec.~II and derive the relaxation of the weak scale in Sec.~III.
Section~IV discusses the accompanying evolution of the vacuum energy and the role of inflation.
In Sec.~V we study membrane nucleation and the longevity of our vacuum.
We conclude in Sec.~VI.

\section{Minimal model}\label{sec:model}

We consider an extension of the Standard Model (SM) by a totally antisymmetric three-form gauge field $A^{\mu \nu \rho}$ 
together with its natural source,
a 3D membrane charged under this field. The action is given by
\begin{equation}\label{eq:S_1}
\begin{aligned}
\hspace{-3 mm}
    S
    =
    &
    -T \int \mathrm{~d}^3 \xi \sqrt{-g^{(3)}}+\frac{e}{6} \int \mathrm{~d}^3 \xi A_{\mu \nu \rho} \hat{\epsilon}^{\mu \nu \rho}\\
    &-\frac{1}{48} \int \mathrm{~d}^4 x 
    \sqrt{-g} F_{\mu \nu \rho \sigma} F^{\mu \nu \rho \sigma}
    +
    S_{\rm grav}
\end{aligned}
\end{equation}
where $\xi^{i = 0,1,2}$ labels the membrane world volume coordinates, $x^\mu(\xi)$ specifies its embedding into four-dimensional spacetime with $g^{(3)}$ the induced metric on the membrane and 
$\hat{\epsilon}^{\mu \nu \rho} \equiv (\partial x^\mu / \partial \xi^a)
(\partial x^\nu / \partial \xi^b)
(\partial x^\rho / \partial \xi^c)
\epsilon^{abc}$.~\footnote{We use the metric signature $(-,+,+,+)$ in spacetime and $(-,+,+)$ on the  membrane worldvolume.}
The energy density per unit worldvolume of the membrane is characterized by its tension $T$ and $e$ denotes the membrane charge times the gauge coupling associated with the three-form gauge field. The corresponding four-form field strength is defined as $F_{\mu \nu \rho \sigma} \equiv (1/24) \partial_{[\mu} A_{\nu \rho \sigma]}$ and $S_{\rm grav}$ is the gravitation action
\begin{equation}\label{eq:S_grav}
 S_{\rm grav} = 
    \frac{1}{2}
    \int \mathrm{d}^4 x \sqrt{-g}\left( m^2_{\rm pl} R + 2 \Lambda_0  \right)
    - \oint \mathrm{d}^3 x \sqrt{-\hat{g}} m^2_{\rm pl} K .
\end{equation}
where $m_{\rm pl}$ denotes the reduced Planck mass and $\Lambda_0$ the bare cosmological constant. The last term is the Gibbons--Hawking--York boundary term~\cite{York:1972sj,Gibbons:1976ue} with $\hat{g}_{ab}$ the induced metric on the boundary and $K$ the trace of its extrinsic curvature.

We further introduce a linear coupling between the three form gauge field and the SM Higgs field by requiring the new coupling is renormalisable and gauge invariant,~\footnote{We can relax the renormalizability condition and add higher dimensional operators of the form 
\begin{equation}
    \sum_n c_n \frac{F_4^{1+n}}{M_{\rm cut}^{2n}} \vert H \vert^2
\end{equation}
where we used a short-hand notation for the four-form field strength $F_4 =d A_3$, and $M_{\rm cut}$ is the UV cutoff scale. For the initial four-form flux mildly smaller than $M_{\rm cut}^2$, all higher-order terms are subleading and our mechanism and final outcome are not very sensitive to these terms.}
\begin{equation}\label{eq:V_H}
 V_H = 
 \left(M_0^2 + \frac{y}{24} 
    \bar \epsilon_{\mu \nu \rho \sigma} F^{\mu \nu \rho \sigma}\right)
    |H|^2 + \lambda|H|^4 .
\end{equation}
Here $y$ is a dimensionless coupling constant and $\bar \epsilon_{\mu \nu \rho \sigma} \equiv - \sqrt{-g} \epsilon_{\mu \nu \rho \sigma}$ is the Levi-Civita tensor.
The parameter $M_0$ is a mass scale, 
which is assumed, according to the naturalness principle, to be of the same order as the ultraviolet (UV) cutoff scale $M_{\rm cut}$.

In addition, one must include the total-derivative boundary term
$S_b$ to ensure that the action has a well-defined variation under the boundary conditions with fixed background four-form field~\cite{Gibbons:1976ue}
\begin{equation}\label{eq:S_boundary}
    S_b =
    \frac{1}{6} \int \mathrm{~d}^4 x 
    \partial_\mu\left[\sqrt{-g}
    \left(F^{\mu \nu \rho \sigma} A_{\nu \rho \sigma}
    + y \bar \epsilon^{\mu \nu \rho \sigma} A_{\nu \rho \sigma}|H|^2\right)\right]
\end{equation}
The complete action then consists of the four-form sector, 
the Standard Model action with the Higgs and membrane coupling,
the boundary term required for consistency of the variational principle, and the gravitational sector with a bare cosmological constant $\Lambda_0$.

In this paper, we propose a \textit{dynamical solution} to the hierarchy problem through the bubble nucleation induced cosmological reduction of the four form flux value, which is then linked to the relaxation of the weak scale and the longevity of the universe. A key feature enabling such dynamical evolution is to take the coupling $e$ being a function of the Higgs vacuum expectation value (vev) $\langle H^\dagger H \rangle = v^2/2$. As we describe below, this generates a novel and elegant feature: smallness of the weak scale, longevity of the universe, and an emergent 3-form global symmetry are all interlinked through self-adjusted dynamical evolution.

Before we describe our naturalness mechanism, let us briefly mention 3-form global symmetry of the theory. Under 3-form symmetry, the 3-form gauge field, here denoted simply as $A_3$, shifts as $A_3 \to A_3 + \lambda_3$, where $\lambda_3$ is a closed 3-form symmetry transformation parameter. The kinetic term $F_4 \wedge * F_4$ is manifestly invariant under this symmetry, and in the absence of dynamical charged object, i.e.~3d membrane, every value of 4-form flux corresponds to a superselection sector. 
Introduction of membrane breaks the superselection rule and transitions from one 4-form flux sector to another become possible through instanton-induced tunneling processes. In our theory, $e (v)$ being a function of the Higgs vev, the violation of 4-form flux superselection rule is connected to the size of the weak scale. This link is at the heart of our mechanism, which we describe now.~\footnote{It is an interesting and important question if our theory with $v$-dependent coupling $e$ can arise from a more fundamental theory, e.g.~theory of quantum gravity. While the fact that all parameters in low energy results from stabilized moduli in string theory suggests that it is plausible to consider $e (v)$, we do not provide a definite answer and leave it for future studies.}

\section{Relaxation of weak scale by 3-form symmetry breaking}\label{sec:steps}

To understand the dynamical evolution of the coupled system, we first study the equations of motion for the relevant fields. Let us first consider a constant $e$.
For the Higgs sector, 
we focus on the neutral component $h$, 
defined through the Higgs doublet as $H = (0,h/\sqrt{2})$. For the three-form gauge field, 
its field strength $F_{\mu \nu \rho \sigma}$ is a top form in $3+1$ dimensions 
and therefore carries no propagating degrees of freedom, similarly to (1+1)d Maxwell theory. Nevertheless, 
it can still support a nontrivial background value. In general, 
the field strength can be written as
$F^{\mu \nu \rho \sigma} = f \epsilon^{\mu \nu \rho \sigma}/\sqrt{-g} $, where $f$ parametrizes the value of the constant background flux. 

With this notation, the EoMs take the form
\begin{align}
\partial_\mu \partial^\mu h
&= -\bigl(-M_0^2 + y f\bigr) h + \lambda h^3 ,
\label{eq:hEoM}\\
\epsilon^{\mu\nu\rho\sigma}
\partial_\mu \!\left( f + \frac{y}{2}|h|^2 \right)
&= -e \int \mathrm{d}^3 \xi \, \delta^4\!\bigl(x-x(\xi)\bigr) \hat{\epsilon}^{\nu \rho \sigma}.
\label{eq:fEoM}
\end{align}
Let us consider a homogeneous Higgs configuration with vacuum expectation value $\langle h \rangle = v$. Eq.~\eqref{eq:hEoM} then implies that the Higgs vev is determined by the four-form flux according to $v^2 = (yf - M_0^2)/\lambda$. In this work, we consider the initial conditions $f_0$ and $M_0$ such that $v_0^2 > 0$, i.e.~the universe started in the electroweak symmetry (maximally) breaking phase.~\footnote{
In our dynamical scenario with $v$-dependent coupling $e(v)$ discussed below the early universe is dominated by four-form flux energy density, and hence is dark energy dominant.} 

We first consider the limit $e \rightarrow 0$, 
in which the membrane is completely decoupled from the four-form gauge field.
In this limit, Eq.~\eqref{eq:fEoM} implies that the combination $ f+y v^2/2 $ is conserved.~\footnote{For constant $x=|H|^2$, $yxF_4$ shifts the theta angle to $\theta_{\rm eff}=\theta_0+2\pi yx/e$. As in 2D Maxwell theory~\cite{Cordova:2019jnf}, the compact holonomy $a=e\int_{\Sigma_3}A_3$ describes a quantum particle on a ring. Without charged membranes, its conserved momentum is $p_a=E/e+\theta_{\rm eff}/(2\pi)=n\in\mathbb Z$ (where $F_4=E\,\mathrm{vol}_4$), with $E_n=e(n-\theta_{\rm eff}/2\pi)$ and the energy density $\rho_n^F=E_n^2/2$. The full gauge spectrum is $2\pi$-periodic, but each fixed-$n$ branch is nonperiodic, since $\rho_n^F(\theta_{\rm eff}+2\pi)=\rho_{n-1}^F(\theta_{\rm eff})$. This relabeling imposes no periodicity on $x$ or $V_0(x)$.
}
Therefore, both the flux $f$ and Higgs vev $v$ remain fixed at their initial value. As discussed in the previous section, this just reflects the fact that, in the absence of coupling between the three-form gauge field and the membrane, the system possesses an exact three-form global symmetry, and hence the four-form flux is globally conserved.

We now switch on the membrane coupling. 
Once the membrane is coupled to the three-form gauge field, the three-form symmetry is explicitly broken.~\footnote{This is in complete analogy with QED. In the absence of charged matter, QED possesses $U(1)^{(1)}$ electric 1-form symmetry. The introduction of charged matter carrying $N$ units of the minimal charge breaks this down to $\mathbb{Z}_N^{(1)}$.} 
Consequently, both the four-form flux $f$ and the Higgs vev $v$ are promoted to dynamical variables, 
and tunneling between vacua with different values of $f$ and $v$ becomes possible. 
From Eq.~\eqref{eq:fEoM}, we see  both $f$ and $v$ remain constant on either side of the membrane, 
but exhibit a discontinuity across the membrane worldvolume:
\begin{equation}\label{eq:discontinuity}
    \Delta \left(f + \frac{y}{2} v^2\right) = e.
\end{equation}

\begin{figure}[!t]
    \centering
    \includegraphics[width=1.0\linewidth]{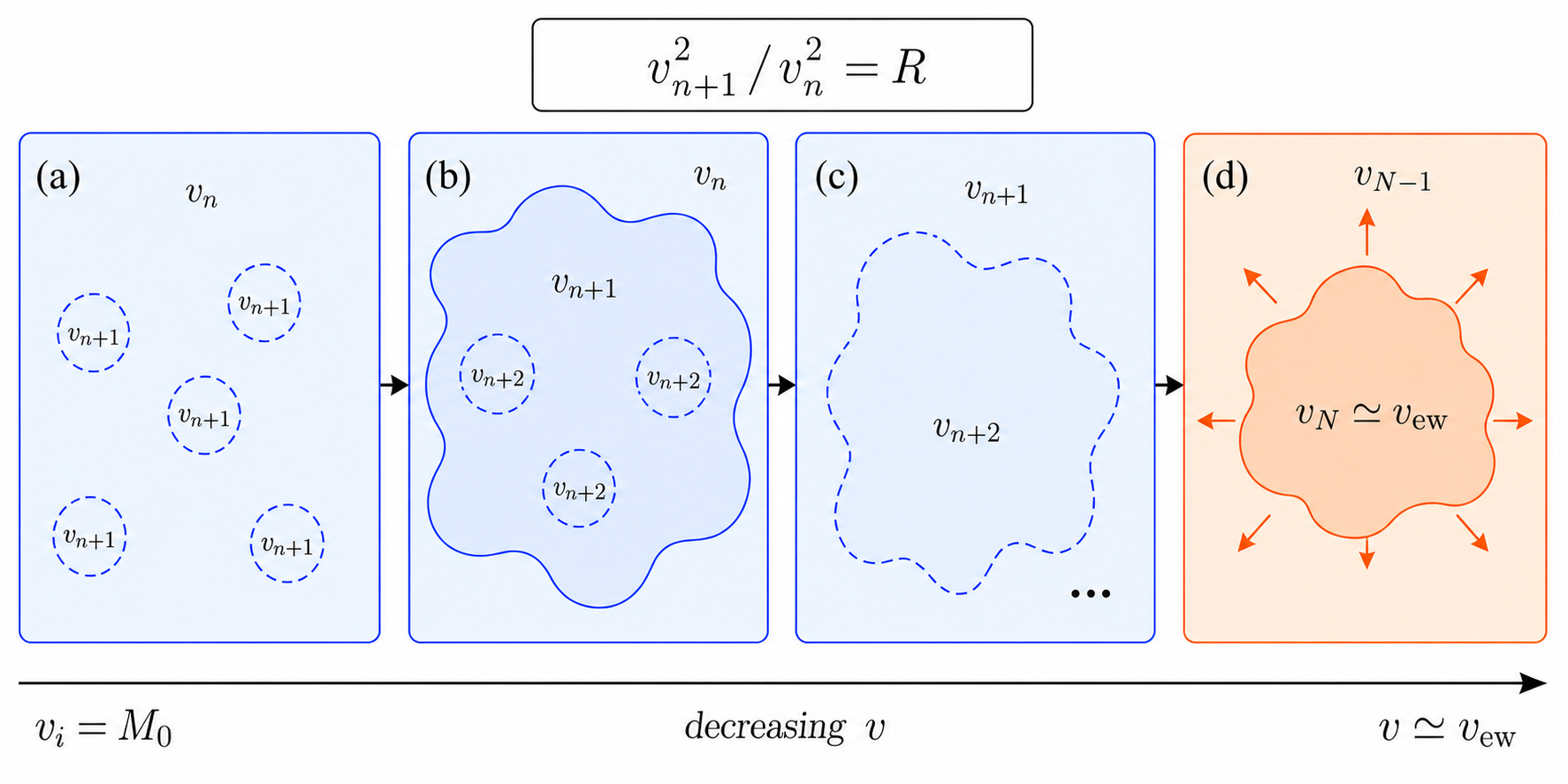}
    \caption{Schematic illustration of the cascade of membrane nucleation. 
    The four-form flux and the Higgs vacuum expectation value decrease across each downward transition, 
    while the field-dependent membrane charge drives the system rapidly toward the electroweak vacuum within $N$ steps. 
    Throughout the cascade, the nucleated bubbles percolate efficiently, an essential condition for the \textit{dynamical} solution vs creating a landscape. }
    \label{fig:sketch}
\end{figure}

By analogy with Schwinger pair production, the above equation indicates that a membrane is nucleated by extracting energy from the vacuum (e.g. in the background of strong four-form flux), corresponding to a discharge of the combination $f + y v^2/2$ by one unit of membrane charge. 
The nucleated membrane then expands at the speed of light, and additional membranes may nucleate in its interior leading to further reduction of $f + y v^2/2$. 
This cascade continues until the nucleation rate becomes sufficiently suppressed. This suppression can occur either because the vacuum energy released by further discharge is no longer enough to compensate for the membrane tension, or because the coupling $e$ runs to a significantly small value. The second possibility is not realized in constant-$e$ case (as in all existing works) and our construction corresponds to a specific realization of it. 
A schematic plot of this process is shown in Fig.~\ref{fig:sketch}.
Assuming that the initial Higgs vev is of order the cutoff scale, $v \sim M_{\rm cut}$, 
the Higgs EoM~\eqref{eq:hEoM} then implies that the discharge of the four-form flux simultaneously relaxes the Higgs vev, with each step controlled by the membrane charge $e$. 
In this way, the Higgs vev is dynamically driven down from the ultraviolet cutoff scale and eventually approaches the electroweak (EW) scale.

\begin{figure*}[!t]
    \centering
    \includegraphics[width=1.0\linewidth]{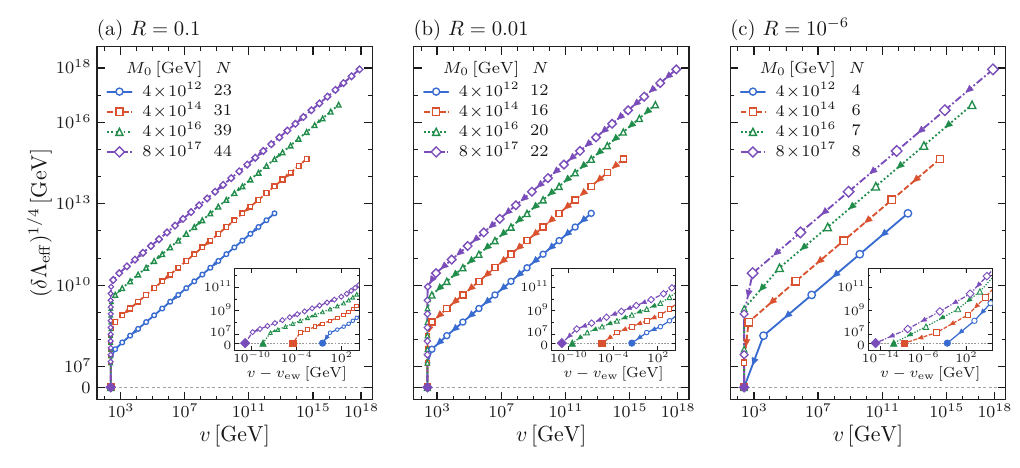}
    \caption{ 
    Evolution of the Higgs vev and vacuum energy for (a) $R = 0.1$, (b) $R = 0.01$ and (c) $R = 10^{-6}$.
    Each curve starts at $v_0 = M_0$ and approaches the fixed point $v_{\rm ew} = 246.22\,{\rm GeV}$.
    Arrows indicate the direction of flux discharge, 
    and $N$ denotes the number of membrane nucleations required to reach the first long-lived vacuum.
    The insets show the final steps of the cascade as a function of $v-v_{\rm ew}$ on logarithmic axes.
    We adopt the benchmark values $y=0.3$, $\lambda=0.084$, $T^{1/3}=10^7\,{\rm GeV}$, and $H_{\rm inf}=10^6\,{\rm GeV}$.
    }
    \label{fig:lambdaeffv}
\end{figure*}

We now take $e$ to be a function of the Higgs vev $v$. As we show, this choice generates a list of rather surprising and favorable features.
The coupling $e$ has mass dimension two and we assume that $e$ is a function of the Higgs vev square $v^2$ on the membrane. 
Without loss of generality, we assume that 
$e$ is a polynomial function of  $v^2$, which can be written as
\begin{eqnarray}
    e  = e_0 
    \left(v^2 + \frac{v^4}{M^2_{\rm cut}} + O\left(\frac{v^n}{M_{\rm cut}^{n-2}}\right)\right)
\end{eqnarray}
where $e_0$ is a dimensionless coupling, $n$ is even and $M_{\rm cut}$ denotes the cutoff scale. 
As long as  $v < M_{\rm cut}$ (need not be hierarchically small), the higher order terms are  suppressed, and the leading contribution is simply quadratic in the Higgs vev, $e \simeq e_0 v^2$. 
Under this assumption, 
the discontinuity condition \eqref{eq:discontinuity} can be written as
\begin{equation}
    \left( f_O + \frac{y}{2} v_O^2   \right)
    -
    \left( f_i + \frac{y}{2} v_i^2   \right)
    = e_0 v_O^2
\end{equation}
Here, $f_{i,O}$ and $v_{i,O}$ are the four-form flux and the Higgs vev inside and outside the membrane, respectively,
and we define the side with the larger field value as the outside region.
In the parameter regime where the change in $v$ through membrane nucleation is large, 
one has $v_O \gg v_i$. 
Therefore, the value of $v$ on the membrane wall is dominated by the Higgs vev outside the membrane, $v_O$, and accordingly we approximate the membrane charge on the right-hand side of the equation as $e \simeq e_0 v_O^2$.~\footnote{The precise determination of $e (v)$ is a question of consistent UV completion. Here, we take effective field theory perspective, and given $e (v_i, v_O)$ it is sensible that $e$ is approximated as $e (v_i, v_O) \approx e (v_O)$ for $v_O \gg v_i$.}
The above equation implies that, at each iteration, 
the jump in the combination $f + y v^2/2$ is controlled by the Higgs vev $v$.
Assuming that our universe starts in the broken phase with a Higgs vev of order the cutoff scale,  
since $v$ is large at the beginning, the relaxation of the Higgs scale is initially large in size and also rapid in time. 
The first few membrane nucleation events then can scan a broad range of Higgs vev scales, thereby efficiently driving the Higgs vev toward much smaller values. 
This should be contrasted with constant $e$ case. In that case, to be able to scan fine enough $v^2$, one is forced to take very small $e$. This leads to continuously very slow transition processes, most likely failing to satisfy percolation condition in each step. This means that the final outcome is a vast landscape, rather than a single universe. In our case, the Higgs vev dependent $e (v)$ creates three beneficial features. First, it makes the first few transitions very large and fast. This enables very efficient relaxation both in size and in rate. This in turn means that our mechanism is a \textit{dynamical} solution to the hierarchy problem. Third, the self-adjusted feedback chain $(v^2, f) \to e (v) \to (v^2 ,f) \to e(v)$ creates a self-adjustment with an attractor, and correlates  the size of weak scale, lifetime of the Hubble patch, and the goodness of 3-form symmetry. 

Let us illustrate the features discussed above quantitatively. Since $f$ and $v$ are related by the EoM in each stationary phase, the iteration equation of $v^2$ can be further simplified to~\footnote{If we instead keep a correction in the coupling $e=e_0v^2(1+c v^2/\Mcut^2)$, the reduction factor $R$ changes to $R-(1-R)c v^2/\Mcut^2$. As we demonstrate in detail below, our mechanism can successfully reduce the weak scale down to the observed value for $R$ as large as $R \sim 10^{-2}$. This implies that corrections in the coupling $e$ impose only a mild condition $v \lesssim 0.1 \Mcut$.}
\begin{equation}
    \frac{v_i^2}{v_O^2}
    = 1 - \frac{2 e_0 y }{2 \lambda + y^2}
    \equiv R
\end{equation}
We see that the ``reduction factor'' $R$ between the Higgs vevs in the two vacua separated by the membrane is determined by the dimensionless parameters $\lambda$,\,$y$ and $e_0$. 
For example, one can set the ratio $R = 10^{-6}$ by choosing $y = 0.3$, $\lambda = 0.084$ and $e_0 \simeq 0.43$. 
This illustrates that $O(1)$ choice of $\lambda$,\,$y$ and $e_0$, but with a bit of adjustment among them, is sufficient to obtain small enough reduction factor, which in turn makes the overall evolution efficient enough. More precisely, although each parameter can individually satisfy Dirac naturalness, achieving the desired value of $R$ requires collective fine-tuning the relation among $\lambda$, $y$, and $e_0$ to a relative precision of order $R$. 
Nevertheless, as we show below, our mechanism can dynamically relax the weak scale from $M_{\rm cut}\sim m_{\rm pl}$ down to its observed value while ensuring that the lifetime of our current Hubble patch is at least as long as the age of the universe. Remarkably, both requirements can be satisfied even for $R$ as large as $\mathcal{O}(10^{-2})$. The benchmark values $R=10^{-6}$ and $M_{\rm cut} = 4 \times 10^{14}\,{\rm GeV}$ adopted in our discussion are chosen purely for illustrative purposes.

Going back to our earlier discussion, for the choice of $\lambda$,\,$y$ and $e_0$ made above, after approximately six iterations, the Higgs vev is driven down from the Planck scale $m_{\rm pl}$ to the value very close to zero.
Within this framework, $v=0$ acts as an attractor point, and the vev continues to evolve toward it. Our mechanism ensures the vev evolves efficiently to a value exponentially smaller than its initial value.

An intriguing aspect of this scenario is that, unlike in many conventional approaches to the hierarchy problem, the observed electroweak scale $v_{\rm ew}$ enjoys no privileged status. The dynamics singles out $v=0$ as the attractor, with $v_{\rm ew}$ being merely a transient value encountered along the way. We happen to live in a Hubble patch in which the vacuum with $v=v_{\rm ew}$ is sufficiently long-lived. In this sense, the electroweak scale, much like the age of the universe, is a quantity whose observed value depends on when in cosmic history we happen to measure it.

Alternatively, we can introduce a nonzero attractor point $v_\star$
by choosing the coupling to be $e=e_0(v_O^2-v_\star^2)$.
In particular, to single out the observed EW vacuum precisely as
the endpoint of the evolution, 
we can set $v_\star=v_{\rm ew}\simeq 246\,{\rm GeV}$.
The reduction factor $R$ then becomes
\begin{equation}
    R = \frac{v_i^2 - v^2_{\rm ew}}{v_O^2 - v^2_{\rm ew}}
    \label{eq:rationR2}
\end{equation}
This expression shows clearly that what gets relaxed in our solution is not just the absolute value of the weak scale, but rather the ``distance'' $\Delta v^2$ from the attractor point. In this case, the origin of the electroweak scale is not explained. The setup considered here does provide a way to relax to it.

In addition to driving the Higgs vev toward the electroweak scale, the model also needs to reproduce the observed Higgs mass. 
Away from the membrane, the equation of motion for the
three-form gauge field implies that the combination
$q \equiv f + yh^2/2$ is conserved.
Consequently, for a given value of $q$, the four-form flux
adjusts to the Higgs field according to $f=q-yh^2/2$.
The effective potential for the Higgs field is therefore
\begin{equation}\label{eq:V_eff_Higgs mass}
    V_{\rm eff}(h)
    =
    \frac{1}{2}\left(q-\frac{y}{2}h^2\right)^2
    +\frac{1}{2}M_0^2h^2
    +\frac{1}{4}\lambda h^4.
\end{equation}
The first term is simply the energy density $f^2/2$
stored in the four-form field, whose dependence on the
Higgs field arises precisely through the interaction
introduced in Eq.~\eqref{eq:V_H}.%
\footnote{In differential-form notation, the interaction
takes the form $y\int F_4 |H|^2$, which is metric
independent and hence makes no direct contribution to
the energy-momentum tensor. It does, however, modify
the relation between the four-form flux $f$ and the
conserved quantity $q$, thereby inducing a Higgs-field
dependence in the four-form energy density.}

From \eqref{eq:V_eff_Higgs mass} we see that in this theory the flux $q$ thus scans the Higgs mass parameter $M_0^2-yq$, while the coupling to the three-form gauge field shifts the Higgs quartic coupling from $\lambda$ to $\lambda+y^2/2$. The Higgs mass in a broken phase vacuum is therefore 
\begin{eqnarray}
    m_h^2 = (2\lambda+y^2)v^2 .
\end{eqnarray}
%
% %
Reproducing the observed value then requires
$\lambda+y^2/2 \simeq 0.129$.
As a benchmark, we take $y=0.3$ and $\lambda=0.084$.
In Fig.~\ref{fig:lambdaeffv}, 
we consider three values of the reduction factor, 
$R=0.1$, $0.01$, and $10^{-6}$,
with $e_0=0.43(1-R)$ in each case.
This choice is used in all numerical estimates below.~\footnote{To be completely precise, one needs to take into account the renormalization group flow of the Higgs quartic coupling. In this work, we take the mentioned value as an illustration purpose, and leave more detailed phenomenology for future studies. }

\section{Vacuum Energy and Inflation}\label{sec:cosmo}

We next discuss the aspects of the cosmological constant. In addition, we describe how inflation can be incorporated in our setup, hence reheating is successfully achieved.

We envisage a cosmological history in which the relaxation of the weak scale through successive membrane nucleations precedes the observable stage of inflation. Depending on the initial four-form flux and the inflationary energy scale, the nucleation cascade may begin either before or during inflaton domination. As the Higgs vev decreases, further membrane nucleation becomes increasingly suppressed, eventually leaving the Universe in a long-lived vacuum with a small weak scale. We assume that inflation subsequently continues for a sufficient number of e-folds to stretch a region of this vacuum beyond the size of our observable Universe, generate the observed primordial density perturbations, and dilute any relics produced during the preceding transitions. The decay of the inflaton then reheats the Universe and initiates the standard hot Big Bang evolution.

In our model, the coupled four-form flux and Higgs field both contribute to the vacuum energy, and therefore to the effective cosmological constant (CC), $\Lambda_{\rm eff}$. 
For this reason, the CC value is scanned simultaneously with the Higgs vev as bubble nucleation proceeds.
Using the relation between $f$ and $v$, the expression of $\Lambda_{\rm eff}$ can be written as 
\begin{eqnarray}
    \hspace{-5mm}
    \Lambda_{\rm eff} &=&
     \left(
    \frac{(\lambda v^2 + M_0^2)^2}{2 y^2}
    +\frac{1}{2} M_0^2 v^2
    + \frac{1}{4} \lambda v^4
    \right) -\Lambda_0 
    + \Lambda_{\rm inf} \nonumber \\
    & =&
     \left(
    \frac{q^2}{2}
    - \frac{2 \lambda + y^2}{8} v^4
    \right) -\Lambda_0 
    + \Lambda_{\rm inf} 
    \label{eq:Lambdaeff}
\end{eqnarray}
where $\Lambda_0$ is a constant counterterm introduced to ensure that the CC at the electroweak Higgs vacuum matches with the observational value $\Lambda_{\rm obs}$. 
Let $v_f$ denote the Higgs vev in the long-lived vacuum reached after $N$ nucleations.
Since the cascade stops before $v$ reaches the fixed point $v_\star$, we impose this matching condition at $v=v_f$,
which gives
\begin{equation}
    \Lambda_{0} =
    \frac{(\lambda v_{f}^2 + M_0^2)^2}{2 y^2}   
    + \frac{1}{2} M_0^2 v_{f}^2 
    + \frac{1}{4} \lambda v_{f}^4
    - \Lambda_{\rm obs}.
\end{equation}
$\Lambda_{\rm inf}$ is the contribution from the inflaton sector, which we discuss in detail below.

Although membrane nucleation can produce particles and potentially reheat the bubble interior~\cite{Giudice:2019iwl}, in the slow-nucleation regime the intervening de Sitter expansion dilutes radiation produced in earlier transitions, while the failure of bubbles to percolate poses an obstacle to generating sufficient entropy within a homogeneous region large enough to encompass our observable universe. Moreover, if we consider a scenario with only a few transitions, as considered above, it appears to be the case that such an evolution provides no established mechanism for generating the observed nearly scale-invariant spectrum of primordial density perturbations.
Therefore, an inflationary phase is still needed as part of whole evolution.~\footnote{A sufficiently long sequence of rapid vacuum transitions can, in principle, sustain inflation and generate primordial density perturbations through the stochastic nature of bubble nucleation, as in chain inflation \cite{Freese:2006fk,Cline:2011fi,Winkler:2020ape}. Such scenarios typically require a very large number of successive transitions per $e$-fold, well beyond the few transitions considered here.} In this work we realize a cosmological scenario in which the inflationary evolution occurs after membrane nucleation has relaxed the Higgs field to the electroweak vacuum. 
From \eqref{eq:Lambdaeff}, one can show that the CC value besides the inflation contribution, $\delta \Lambda_{\rm eff} \equiv \Lambda_{\rm eff} - \Lambda_{\rm inf}$,
is relaxed through the evolution with the same reduction factor $\delta \Lambda^i_{\rm eff}/\delta \Lambda^O_{\rm eff} \approx R$, when $v \ll M_0$.

In Fig.~\ref{fig:lambdaeffv}, we show the evolution of the Higgs vev $v$ and the $\delta \Lambda_{\rm eff}$ in our model for different choices of $M_0$, the initial vev $v_0$, and $R$ (with fixed choices of membrane tension $T$ and inflationary Hubble parameter $H_{\rm inf}$). Despite the different choices of parameters, the relaxation dynamics exhibits a common qualitative pattern, hence a certain level of robustness of the mechanism. Let us now describe the dynamics.
During the first few bubble nucleation events, both
$v$ and $\delta\Lambda_{\rm eff}$ decrease rapidly by
orders of magnitude, with the fractional reduction at
each step controlled by $R$.
This allows for an efficient early-stage relaxation
from very large initial values.

For sufficiently large initial values of $v$ and $f$,
the vacuum energy is initially dominated by the
four-form and Higgs sectors,
$\delta\Lambda_{\rm eff}\gg\Lambda_{\rm inf}$.
The resulting large Hubble rate enhances the Hubble
friction experienced by the inflaton, helping to keep
it approximately stationary during the early stages
of the relaxation.%
\footnote{
Denoting the inflaton by $\chi$, its
equation of motion is
$\ddot\chi+3H\dot\chi+V_{\rm inf}'(\chi)=0$.
In the friction-dominated regime,
$d\chi/dN\simeq
-m_{\rm pl}^2 V_{\rm inf}'/
(\delta\Lambda_{\rm eff}+V_{\rm inf})$,
where $N$ denotes the number of $e$-folds.
Thus, a large $\delta\Lambda_{\rm eff}$ provides
an additional suppression of the inflaton motion.
Such a suppression is not necessary, however, if
the relaxation proceeds sufficiently rapidly
compared with the inflaton evolution.
Furthermore, the onset of inflaton domination and
the effective termination of membrane nucleation
are governed by distinct conditions.
The former occurs when
$\delta\Lambda_{\rm eff}\lesssim\Lambda_{\rm inf}$,
whereas the latter requires a sufficiently suppressed
nucleation rate per Hubble four-volume, as discussed
in the next section.
Consequently, membrane nucleation can continue
during inflaton-driven inflation.}

As $v$ approaches the electroweak scale $v_{\rm ew}$
and $\delta\Lambda_{\rm eff}$ approaches zero,
the scanning step size is dynamically reduced,
allowing $v$ to converge more precisely toward
the electroweak value.
Meanwhile, the Hubble rate approaches $H_{\rm inf}$,
and the inflaton gradually follows its conventional
slow-roll evolution.
Once further membrane nucleation becomes sufficiently
suppressed, inflation continues in the resulting
long-lived vacuum, eventually followed by reheating
of the Universe.

This feature highlights three main advantages of our model. First, the model effectively realizes a self-adjusted varying-step relaxation mechanism. When $v$ and $\delta \Lambda_{\rm eff}$ are large, they relax with large jump, significantly reducing the number of membrane nucleation events required to reach the electroweak regime. Once they are close to $v_{\rm ew}$ and the observational CC value, the evolution automatically proceeds in much finer steps, allowing an arbitrarily precise approach to the target values. 
Second, in addition to these favorable kinematic features, as we show in the next section, the transition occurs rapidly in the initial stage of evolution, and it becomes gradually slower, eventually approaching to a long-lived universe. This way, the age of the universe appears as an outcome of the dynamics, which in turn is correlated with the size of the weak scale. 
Third, as can be seen from the Fig.~\ref{fig:lambdaeffv}, the end point of the evolution 
is insensitive to the initial value $v_0$.
Differences in the initial conditions are quickly erased by the rapid, order-of-magnitude decrease during the early stages, 
after which the system is driven efficiently toward the electroweak vacuum fixed point.

\section{Dynamics of membrane nucleation and emergent longevity of the universe}\label{sec:rates}

Although the classical equations of motion already show that the universe eventually settles into the electroweak (EW) vacuum through membrane nucleation, understanding how the vacuum structure evolves in the course of cosmological evolution, and whether this mechanism is consistent with cosmological observations, still requires the dynamical description of the nucleation process.

%%%%%%%
%%%%%%%

The nucleation process is governed by the competition between the energy cost of creating the membrane and the energy gained by converting its interior to the lower-energy vacuum. The physical origin of the bounce action is most transparent in the flat-space limit. In flat space, the Euclidean worldvolume of a thin membrane of tension $T$ is a three-sphere of area $A_3(\rho)=2\pi^2\rho^3$ enclosing a four-ball of volume $V_4^{\rm flat}(\rho)=\pi^2\rho^4/2$. The bounce action is therefore
\begin{equation*}
 B_{\rm flat}(\rho)=2\pi^2T\rho^3
       -\frac{\pi^2}{2}\Delta\Lambda\,\rho^4 ,
\end{equation*}
where the drop in vacuum energy density, $\Delta\Lambda\equiv\Lambda_{\rm eff}^{O}-\Lambda_{\rm eff}^{i}>0$, includes the changes in both the four-form flux $f$ and the Higgs vev $v$. Extremizing $B_{\rm flat}$ gives the nucleation radius $\bar\rho_{\rm flat}=3T/\Delta\Lambda$. At nucleation, the bubble is momentarily at rest and the energy released in its spatial interior, $(4\pi/3)\bar\rho^3\Delta\Lambda$, exactly supplies the wall energy $4\pi\bar\rho^2 T$, showing that the process is consistent with energy conservation.

The semiclassical decay rate per unit volume is~\cite{Guth:1982pn,Buttazzo:2013uya,Markkanen:2018pdo}
\begin{equation}
 \Gamma/V=\mathcal A e^{-B} .
 \label{eq:decayRate}
\end{equation}
The prefactor $\mathcal A$ has mass dimension four and depends on fluctuations about the bounce. In the absence of an explicit determinant calculation for our de Sitter background, we use the dimensional estimate $\mathcal A\sim\bar\rho^{-4}$, where $\bar\rho$ is the radius of the bubble at nucleation.

\begin{figure}[!t]
    \centering
    \includegraphics[width=1.0\linewidth]{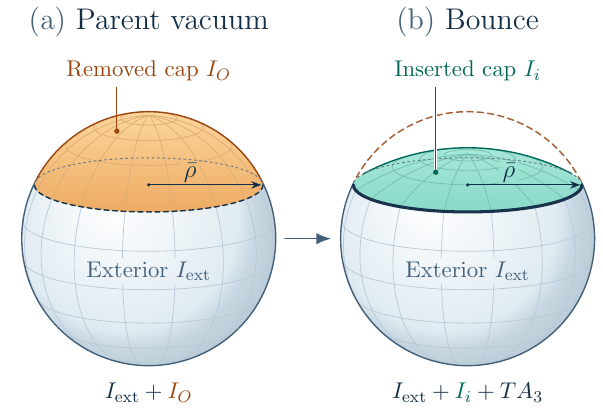}
    \caption{
    \textbf{Membrane nucleation.} The parent cap in (a) is replaced by the flatter daughter cap in (b). The dashed arc traces the removed cap and the heavy line marks the membrane $S^3$. Two angular dimensions are suppressed.
    }
    \label{fig:capReplacement}
\end{figure}

With gravity, the bounce replaces a cap of the parent Euclidean de Sitter four-sphere ($O$) with a daughter cap ($i$) of the same boundary radius $\bar\rho$ (Fig.~\ref{fig:capReplacement}). The common exterior cancels when we subtract the parent action from that of the bounce~\cite{Brown:1987dd,Brown:1988kg},
\begin{equation}
\begin{aligned}
 B &= T A_3(\bar\rho)+I_i-I_O ,\\
 I_a &=-\Lambda_{\rm eff}^a V_4(\bar\rho,H_a)
        -m_{\rm pl}^2 K_a A_3(\bar\rho), \ a=i, O .
\end{aligned}
\label{eq:BounceAction}
\end{equation}
The first term in $I_a$ combines the vacuum and on-shell Einstein--Hilbert actions. In the Gibbons--Hawking--York boundary term, the trace of the extrinsic curvature $K_a$ measures the fractional change in area per unit outward proper distance. The caps have the same boundary area but different $K_a$, so their boundary terms do not cancel.

We write the Hubble parameter as $H_a^2=\Lambda_{\rm eff}^a/(3m_{\rm pl}^2)$~\footnote{Note that during the membrane nucleation, the universe is dominated by the vacuum energy. $H_{a}^{-1}$ is then the de Sitter radius of two regions.} and define $C_a=\sqrt{1-H_a^2\bar\rho^2}$. When both caps are smaller than a hemisphere, $K_a=3C_a/\bar\rho$ and the cap volume is
\begin{equation}
 V_4(\bar\rho,H_a)=\frac{2\pi^2}{3H_a^4}(2+C_a)(1-C_a)^2 .
 \label{eq:fourVolume}
\end{equation}

For $H_a\bar\rho\ll1$ (small bubble approximation), the bulk and boundary terms in $I_i-I_O$ give $+\Delta\Lambda V_4^{\rm flat}$ and $-2\Delta\Lambda V_4^{\rm flat}$, respectively, recovering the flat-space result. Extremizing $B$ yields the Israel junction condition~\cite{Brown:1988kg,Israel:1966rt}, $C_i-C_O=T\bar\rho/(2m_{\rm pl}^2)$. More details are relegated to the Supplemental Material sections. Details on the extrinsic curvature and the volume $V_4$ can be found in Sec.~\ref{app:De Sitter Cap} and the behavior of boundary terms in the flat-space limit is presented in Sec.~\ref{app:boundar term_flat space limit}. Sec.~\ref{app:junction condition} provides discussion of the junction condition.

%%%%%%%
%%%%%%%
From the requirement of naturalness, $M_0$ and $v_0$, or equivalently $v_0$ and $f_0$ (initial four-form flux), are expected to be of the order of the UV cutoff scale. For concreteness of the discussion, let us take $v_0 = M_0 = 4 \times 10^{14}\,$GeV and the inflationary Hubble scale $H_{\rm inf} = 10^6\,$GeV as benchmark values. 
For the same reason, the membrane tension is also expected to be large, 
and we take $T = (10^{7}\,{\rm GeV})^3$ as an example.

When the membrane nucleation starts at large values of Higgs vev $v$ and the background four form flux $f$, 
the vacuum energy drop in each step is much larger than the energy cost required to nucleate a membrane. As we show in Sec.~\ref{app:approx_B}, when the vacuum energy drop dominates both the
background curvature correction and the gravitational self-interaction of the membrane, we have $ \Lambda^O_{\rm eff} - \Lambda^i_{\rm eff} \gg 3 T H_O \gg 3 T^2/4m_{\rm pl}^2$, and the bubble radius is approximated as $\bar \rho \simeq 3T / (\delta \Lambda^{O}_{\rm eff} - \delta  \Lambda^{i}_{\rm eff})$ (recall $\delta \Lambda^{O}_{\rm eff} = \Lambda^{O}_{\rm eff} - \Lambda_{\rm inf}$). This is the same expression we obtained above for the case of flat-space limit. The first condition $ \Lambda^O_{\rm eff} - \Lambda^i_{\rm eff} \gg 3 T H_O$ then just means that the corresponding critical bubble radius $\bar \rho$ is much smaller than the Hubble radius $H_O^{-1}$.
In this regime, as shown in Sec.~\ref{sec:VacenergyDominate}, the bounce action can be approximated by
\begin{equation}
B \simeq 
\frac{27\pi^2T^4}{2 
(\delta \Lambda^O_{\rm eff} - \delta \Lambda^i_{\rm eff})^3}
\label{eq:BounceFlatorLow}
\end{equation}
which reproduces the familiar flat-space result.
For instance, taking $R=10^{-6}$ and
$T=(10^7\,{\rm GeV})^3$, the vacuum energy drop
in the first transition, starting from
$v_0= 4 \times 10^{14}\,{\rm GeV}$, is
$\delta\Lambda_{\rm eff}^{O}
-\delta\Lambda_{\rm eff}^{i}
\simeq\delta\Lambda_{\rm eff}^{O}
\simeq(4.4 \times10^{14}\,{\rm GeV})^4
\gg 3TH_O$.
The corresponding bounce action is extremely small,
$B\ll 1$, suggesting that membrane nucleation in
the early stages of the evolution proceeds without
significant exponential suppression.
Together with the dimensional estimate of the
prefactor, $\mathcal A\sim\bar\rho^{-4}$, and
the fact that $\bar\rho\ll H_O^{-1}$, this
motivates us to consider a scenario in which the
first few membrane nucleation events occur rapidly
compared with the Hubble time.%
\footnote{There is considerable uncertainty in the
determination of the prefactor $\mathcal A$,
particularly in the regime $B\ll 1$, where the
semiclassical instanton approximation itself
ceases to be under theoretical control.
We therefore regard our estimate of the nucleation
rate during the early stages of the evolution as
indicative and assume that the corresponding
transitions proceed efficiently.
A more quantitative investigation of membrane
nucleation in this regime would be of considerable
interest and is left for future work.}

Under this assumption, both the Higgs vev and
$\delta\Lambda_{\rm eff}$ decrease rapidly by
orders of magnitude during the first few
transitions.
An important consequence of this efficient
relaxation is that it also progressively suppresses
further membrane nucleation.
Indeed, since the vacuum energy drop decreases
approximately by a factor of $R$ at each step,
Eq.~\eqref{eq:BounceFlatorLow} implies that the
bounce action increases by a factor of $R^{-3}$
as long as the flat-space approximation remains
valid.
For our illustrative choice of $R=10^{-6}$,
this amounts to an increase in the bounce action
by eighteen orders of magnitude in a single
transition.

\begin{figure}[!t]
    \centering
    \includegraphics[width=1.0\linewidth]{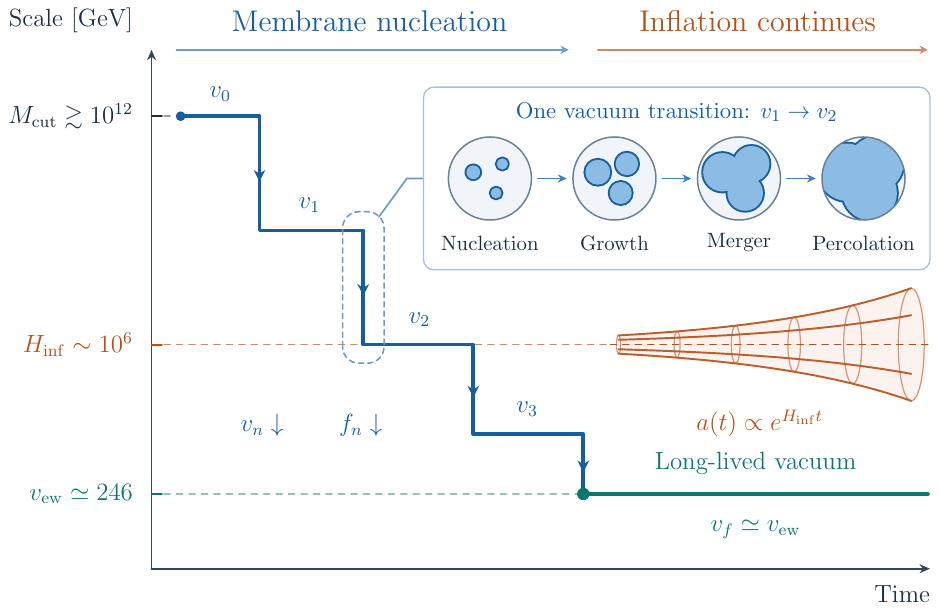}
    \caption{
    Schematic evolution of the Higgs vev during inflation.
    Successive membrane nucleations lower both the Higgs vev $v_n$ (blue steps) and the four-form flux $f_n$. 
    The inset follows a single transition, $v_1 \to v_2$,
    as bubbles of the same daughter vacuum nucleate, grow and merge to form a connected region spanning the patch.
    Near $v_{\rm ew}$, further nucleation is exponentially suppressed, and inflation continues in the long-lived vacuum.
    The orange dashed line marks $H_{\rm inf}$.
    }
    \label{fig:scalespercolation}
\end{figure}

As the relaxation proceeds, the vacuum energy released per unit volume decreases, while the membrane tension remains fixed. Since the energy gained by converting the bubble interior to the lower-energy vacuum scales with its volume, whereas the energy cost of creating the membrane scales with its surface area, a larger bubble is required to maintain the balance between the two. Consequently, the critical bubble radius $\bar\rho$ increases with each successive transition. Assuming that the inflaton potential dominates the expansion by the time gravitational effects become important, so that $H\simeq H_{\rm inf}$, this growth gradually saturates as $\bar\rho$ approaches the de Sitter horizon size, $\bar\rho\simeq H_{\rm inf}^{-1}$.
This corresponds to the regime
$\delta \Lambda_{\rm eff}^O - \delta \Lambda^i_{\rm eff} \ll 3 T H_{\rm inf} $. 
In this limit, the vacuum energy drop can no longer compensate for the energy cost of membrane nucleation, 
and the nucleation rate becomes highly suppressed. 
To see this more explicitly, one can write the bounce action in this regime as (see Sec.~\ref{sec:Infdominate} for details), 
\begin{equation}
B \simeq
\frac{2 \pi^2 T}{H_{\rm inf}^3}
\end{equation}
For the same choice of $T$ and $H_{\rm inf}$, the bounce action is $B \sim 2 \times 10^4$, corresponding to a decay probability of order $P \sim e^{- 2 \times 10^4}$. Further membrane nucleation is therefore exponentially suppressed, and the lifetime of a Hubble patch in this vacuum then far exceeds the remaining duration of inflation and the dynamical time for our universe. We refer to the first vacuum satisfying this condition as the \textit{long-lived vacuum}, in which the nucleation cascade effectively terminates. This corresponds to our current universe. Indeed, for the initial vev $v_0 = 4 \times 10^{14}\,$GeV and $R = 10^{-6}$, we find that the Higgs vev in the long-lived vacuum is $v_f \simeq v_{\rm ew} + 0.3\,{\rm eV}$. By contrast, the transition into the long-lived vacuum remains rapid. The corresponding bubble radius is still much smaller than the Hubble radius, and Eq.~\eqref{eq:BounceFlatorLow} gives $B \simeq 2.7$. Consequently, the universe rapidly relaxes into the long-lived vacuum and remains trapped there for the rest of inflation.
The overall picture is illustrated in Fig.~\ref{fig:scalespercolation}. Starting from an initial Higgs vev of order the cutoff scale, successive membrane nucleations drive the Higgs vev toward the electroweak scale. Depending on the model parameters and the details of the dynamics, inflaton domination may set in either before or after further membrane nucleation becomes exponentially suppressed. Either ordering is viable in principle, provided that a sufficiently long period of inflation takes place in the resulting long-lived vacuum.

For larger membrane tension $T$, the nucleation process terminates earlier, and the difference between the Higgs vev in the final stable vacuum, $v_f$, and $v_{\rm ew}$ (or whatever choice of the fixed point $v_\star$) becomes larger.
However, since $v_\star$ is itself a model parameter,
it can be adjusted slightly so that the final Higgs vev $v_f$ can always match with the experimentally observed value $v_{\rm ew}$.

In the opposite way, we can also consider a smaller $T$ and assuming an electroweak scale inflation scenario. In this scenario, one can make the long lived vacuum with a Higgs vev much closer to the $v_{\rm ew}$. However, taking a small value of membrane tension may, at least naively, imply an additional fine tuning, potentially interpreted as transferring the Higgs Hierarchy problem into the fine tuning problem of membrane tension. More details on low scale inflation and small $T$ solution can be found in Sec.~\ref{sec:LowscaleS} in supplemental material. 

Reaching the homogeneous, long lived electroweak vacuum requires the bubbles to percolate at each unsuppressed step of the nucleation cascade.
A useful dimensionless measure of bubble percolation is the number of nucleations per Hubble four-volume,
\begin{equation}
    \epsilon \equiv \frac{\Gamma/V}{H_O^4} = \frac{\mathcal{A}}{H_O^4} e^{-B}
\end{equation}
and a commonly used criterion for percolation is 
$\epsilon > 0.24$~\cite{Kirkpatrick:1973ni,Guth:1982pn}.
As we mentioned earlier, no first-principle determination of the prefactor $\mathcal{A}$ for the de Sitter space exist at the moment. Below we use $\mathcal{A} \sim \bar{\rho}^{-4}$ for an estimate and it is understood that our conclusion is subject to possible change. During the initial stage of nucleation, $\bar \rho \ll H^{-1}$, and so $\mathcal{A} / H^4 \sim (\rho H)^{-4} \gg 1$. Combined with $B \ll 1$, the percolation is easily achieved.
For large membrane tension case as we consider, 
the bubble radius grows toward the de Sitter horizon during the last few steps of the cascade, such that $\mathcal{A} \sim \bar{\rho}^{-4} \sim H_O^4$. Thus for those late stage transitions with $B \lesssim 1$ the parameter $\epsilon$ is not exponentially suppressed and percolation can still occur.

Finally, we comment on the cosmological constant problem. Although the same membrane dynamics scans the vacuum energy together with the Higgs mass, its numerical spacing is far too coarse to give a natural explanation for the observed CC. For optimistic low scale inflation benchmark with $T = (1 \, {\rm GeV})^3$, $M_0 = v_0 = 4 \times 10^{14}\,{\rm GeV}$, the smallest vacuum energy drop displayed in the Supplemental Material is $10^{-2} \,{\rm GeV}^4$. This remains roughly forty five orders of magnitude above the observed value, $\Lambda_{\rm {obs }} \sim 10^{-47} \mathrm{GeV}^4$. Membrane nucleation alone therefore cannot neutralize the CC. One may instead assume that, after inflation ends, the end point value of the inflaton potential cancels against the residual four form  potential. Such a cancellation is not provided by the scanning dynamics and amounts to an independent finetuning.

\noindent
\section{Conclusion and outlook}\label{sec:end}

In this work we have proposed a dynamical approach to the electroweak hierarchy problem in which the smallness of the weak scale, the longevity of our vacuum and the emergence of a three-form global symmetry are intimately connected.
The Higgs vev determines how strongly a membrane couples to the three-form gauge field.
Nucleation of the membrane, in turn, changes the Higgs vev.
In this way, each transition sets the conditions for the next one.

This self-adjustment reconciles two seemingly competing requirements.
The first few nucleations can scan a broad range of weak scales starting from the ultraviolet cutoff, while the steps become progressively finer as the Higgs vev decreases.
For $e(v)=e_0v^2$, each nucleation removes a fixed fraction of $v^2$, so that $v_{n+1}^2=R\,v_n^2$.
The number of transitions required to span a hierarchy therefore grows only logarithmically with its size.
For instance, with $R=10^{-2}$ and $v_0=m_{\rm pl}$, sixteen transitions give $v_{16}=10^{-16}m_{\rm pl}\simeq 240\,{\rm GeV}$.

What makes this observation particularly interesting is its implication for the time our Universe spends at each step.
In the regime where the released vacuum energy scales as $v^2$ and the bubbles are well inside the horizon, the bounce action grows by a factor of approximately $R^{-3}$ per transition at fixed tension.
For the same $R=10^{-2}$, a decrease of the weak scale by one order of magnitude can thus increase the tunneling exponent by six orders of magnitude.
Even when the bubble radius approaches the de Sitter horizon and this growth saturates, the limiting exponent $2\pi^2T/H_{\rm inf}^3$ can be very large.

If bubbles percolate during the rapid stages, successive transitions can bring an entire region into a common phase in which further nucleation is exceedingly rare.
Inflation can then stretch that region to encompass our observable Universe.

An intriguing aspect of the simplest realization is that the observed weak scale enjoys no privileged status.
The attractor is $v=0$, where the membrane charge vanishes. If these membranes are the only source of explicit breaking, the same limit restores the electric three-form global symmetry.
We may simply live in a Hubble patch in which the mean time to the next transition exceeds the present age of the Universe.
A value that is transient along the relaxation trajectory can, for all practical purposes, be a constant of nature.
We have also shown how a zero of the charge at $v_\star\ne0$ allows the dynamics to approach a prescribed scale with high precision.

\subsection*{Outlook}

Two features give us confidence in this picture.
The relation between successive vevs is independent of the duration of the first transitions.
Moreover, when the late bubbles are well resolved and the semiclassical approximation applies, a large difference in bounce actions makes the hierarchy of lifetimes insensitive to order-one uncertainties in the prefactor.

\medskip\noindent\textit{The origin of the membrane tension.}
Efficient relaxation favors $T^{1/3}$ well below the cutoff. Whether this hierarchy entails fine-tuning depends on the origin of the tension.
Such a separation can arise naturally if warping redshifts the local brane scale~\cite{Giddings:2001yu} or if strong dynamics generates a domain wall tension of order the confinement scale cubed~\cite{Dvali:1996xe}.
It would be interesting to realize the required tension and charge together in either setting.

\medskip\noindent\textit{The Higgs-dependent charge.}
Moduli-dependent couplings are familiar in compactifications~\cite{Bandos:2018gjp,Lanza:2019xxg}.
A dependence of the kinetic normalization on a modulus can change the physical coupling at fixed quantized charge.
Here the challenge is to derive the required jumps in electric displacement consistently with gauge invariance and, for a compact three-form, charge quantization~\cite{Bousso:2000xa}.
The form $e(v)=e_0v^2$ gives a concrete target for such a construction.

\medskip\noindent\textit{The earliest transitions.}
The large initial energy release per unit volume makes
rapid early discharge a plausible working hypothesis.
For $B\ll1$, however, the semiclassical expression
cannot reliably determine the rate.
A microscopic description could determine the wall
thickness independently of the scale $T^{-1/3}$ and
establish how rapidly successive bubbles nucleate
and merge.
An equally important question concerns the interplay
between membrane nucleation and Higgs relaxation.
In this work, we have assumed that, following each
flux discharge, the Higgs field inside the bubble
relaxes sufficiently rapidly toward its new minimum
$v_{n+1}$ before the next membrane nucleates, thereby
justifying the use of $e(v_{n+1})$ for the subsequent
transition.
Establishing the validity of this assumption would
require a microscopic realization of the Higgs-dependent
membrane charge, together with an analysis of the
coupled Higgs and four-form dynamics both during
and after bubble nucleation.
This important question deserves a dedicated
investigation, which we leave for future work.

\medskip\noindent\textit{Cosmological histories and observable signatures.}
Our low- and high-scale inflationary examples illustrate how the expansion rate affects the last few transitions.
Exploring a wider range of initial conditions, tensions and reheating histories would help establish how large a hierarchy can be relaxed while ensuring survival to the present. An especially interesting case is an initially symmetric phase with $v_0=0$, for which the minimal charge law shuts off the discharge.
Transitions during the observable stages of inflation might also leave imprints in gravitational waves or primordial density perturbations~\cite{Chialva:2010jt,An:2020fff,Cline:2011fi}. Throughout this work, we assume the relaxation occurs prior to the last 60 e-fold of inflation.  This assumption simplifies the analysis, but strictly speaking, it is not necessary. It remains interesting to investigate the viability of the alternative scenario, and possible associated signals. 

\medskip\noindent\textit{The emergence of symmetry.}
Can one quantify how accurately the electric three-form symmetry holds at a small but finite weak scale? The response to a background theta angle, associated with the magnetic $(-1)$-form symmetry, offers a complementary probe of the flux sectors~\cite{Anber:2024gis,Aloni:2024jpb}.
More broadly, our results suggest that cosmological evolution can bring the Universe close to a point of enhanced symmetry and that the very proximity to this point can keep it there for cosmological times.

\section*{Acknowledgements}

We are grateful to Seth Koren and Aurora Ireland for discussions in the early stage of this project and Raffaele Tito D'Agnolo for helpful conversations.

The work of SH and YC is supported by the National Research Foundation of Korea (NRF) Grants RS-2023-00211732, RS-2024-00405629, RS-2026-25481264, and by the Samsung Science and Technology Foundation under Project Number SSTF-BA2302-05, by the POSCO Science Fellowship of POSCO TJ Park Foundation, and by the grant for the ``KAIST-KIAS Joint Research Program'' funded by the Korea Advanced Institute of Science and Technology and the Korea Institute for Advanced Study (N11260058). The work of SH is further supported by The Ewon Assistant Professorship at KAIST. LTW
is supported by the Department of Energy grant DE-SC0009924.

In preparing this manuscript, we used ChatGPT (OpenAI) to assist with language editing, generate certain images, improve presentation of bounce action and vacuum transition, and review literature. The authors take full responsibility for the scientific content and the final presentation of this work.

\renewcommand{\bibfont}{\normalem\small
\setlength{\baselineskip}{10.15pt}}
\bibliographystyle{utphys}
\bibliography{ref_v6}

\vspace{15mm}

\clearpage
\onecolumngrid

\begin{center}
   \textbf{\large SUPPLEMENTAL MATERIAL \\[.2cm] ``Small Weak Scale, Longevity of the Universe, and Emergent 3-Form Global Symmetry''}\\[.2cm]
  \vspace{0.05in}
  {Yu Cheng, Sungwoo Hong, LianTao Wang}
\end{center}

\setcounter{equation}{0}
\setcounter{figure}{0}
\setcounter{table}{0}
\setcounter{page}{1}
\setcounter{section}{0}
\makeatletter
\renewcommand{\thesection}{S-\Roman{section}}
\renewcommand{\theequation}{S-\arabic{equation}}
\renewcommand{\thefigure}{S-\arabic{figure}}

%%%%%%%%%%%%%%%%%%%%%%%%%%

\section{Geometry of a Euclidean de Sitter cap} \label{app:De Sitter Cap}

An $O(4)$-symmetric membrane bounce replaces a cap of the parent four-sphere ($O$) by a cap of the daughter four-sphere ($i$)~\cite{Brown:1987dd,Brown:1988kg}. Both caps end on a round $S^3$ of radius $\bar\rho$. Their boundary areas agree, but the rate at which the area grows toward the wall depends on the curvature of each cap.

\begin{figure}[!htbp]
    \centering
    \includegraphics[width=0.4\linewidth]{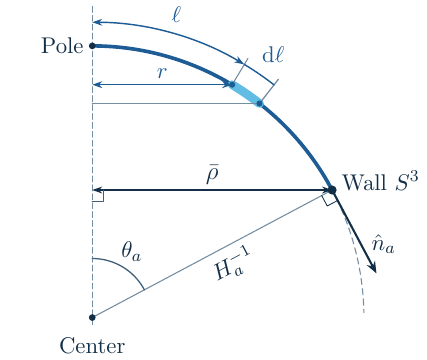}
    \caption{
    \textbf{Slicing the cap.} Each point along the blue arc labels an $S^3$ of radius $r$ that shrinks to a point at the pole. The highlighted segment represents a shell of proper thickness $d\ell$. 
    The outward normal $\hat n_a$ to the wall is tangent to the four-sphere. The center and the radial line of length $H_a^{-1}$ belong to the auxiliary Euclidean embedding.
    }
    \label{capSM:fig}
\end{figure}

For $a=i,O$, write $\Lambda_a\equiv\Lambda_{\rm eff}^a$ for the vacuum energy density, including the four-form and Higgs contributions, and let $H_a^2=\Lambda_a/(3m_{\rm pl}^2)$. In Fig.~\ref{capSM:fig}, an arc of proper length $\ell$ from the pole subtends an angle $H_a\ell$. Projecting the radius $H_a^{-1}$ horizontally gives the slice radius $r$ in the metric
\begin{equation}
 ds^2=d\ell^2+r^2(\ell)\,d\Omega_3^2,\qquad
 r(\ell)=\frac{\sin(H_a\ell)}{H_a}.
 \label{capSM:metric}
\end{equation}
Here $d\Omega_3^2=\gamma_{AB}dy^A dy^B$ is the unit three-sphere metric. Both the removed and inserted caps are smaller than a hemisphere. At the common wall, $r(\ell_{w,a})=\bar\rho$, so the angle $\theta_a$ and the radial slope $C_a$ satisfy
\begin{equation}
 \theta_a=H_a\ell_{w,a},\qquad \sin\theta_a=H_a\bar\rho,\qquad 
 C_a\equiv\cos\theta_a=\sqrt{1-H_a^2\bar\rho^2}
       =r'(\ell_{w,a}) .
 \label{capSM:cos}
\end{equation}

\noindent\textit{Extrinsic curvature and area.}
Let $e_A^\mu=\partial x^\mu/\partial y^A$ be tangent vectors to a slice, $\hat{g}_{AB}=g_{\mu\nu}e_A^\mu e_B^\nu$ its induced metric, and $n^\mu$ its outward unit normal. The extrinsic curvature measures how the normal turns as one moves along the slice. We use the sign convention
\begin{equation}
 K_{AB}=e_A^\mu e_B^\nu\nabla_\mu n_\nu,\qquad
 K=\hat{g}^{AB} K_{AB}.
 \label{capSM:def}
\end{equation}
In Gaussian normal coordinates, $n=\partial_\ell$ and $g_{\ell A}=0$, so $K_{AB}=-\Gamma^\ell_{AB} =\tfrac12\partial_\ell \hat{g}_{AB}$. With $\hat{g}=\det \hat{g}_{AB}$, the determinant identity gives
\begin{equation}
 \partial_\ell\ln \sqrt{\hat{g}}
 =\tfrac12 \hat{g}^{AB}\partial_\ell \hat{g}_{AB}=K .
 \label{capSM:area}
\end{equation}
Thus a small outward displacement $\delta\ell$ changes each area element $dA=\sqrt{\hat{g}} \,d^3y$ by the fraction $K\,\delta\ell$ to first order. In general, $dA_3/d\ell=\int K\,dA$. Here $K$ is constant over each slice, so it can be taken outside the integral. Since $\hat{g}_{AB}=r^2\gamma_{AB}$ and $A_3=2\pi^2r^3$,
\begin{equation}
 K_{AB}=\frac{r'}{r} \hat{g}_{AB},\qquad
 K=\frac{1}{A_3}\frac{dA_3}{d\ell}=3\frac{r'}{r}.
 \label{capSM:trace}
\end{equation}
Each of the three tangent directions stretches by the same fraction $dr/r$. Their contributions add to give
\begin{equation}
 K_a=\left.\frac{3}{r}\frac{dr}{d\ell}\right|_{\ell_{w,a}}
 =\frac{3C_a}{\bar\rho} .
 \label{capSM:wall}
\end{equation}
In flat space $r=\ell$, so even there a spherical wall has nonzero extrinsic curvature $3/\bar\rho$.

\medskip\noindent\textit{Cap volume.}
The same family of slices gives the four-volume. The highlighted shell in Fig.~\ref{capSM:fig} contributes $dV_4=A_3(r)\,d\ell$. Its thickness is measured along the meridian. Since $dr=\cos(H_a\ell)\,d\ell$, a fixed increment $dr$ corresponds to a thicker shell as the slice approaches the equator. Thus
\begin{equation}
 V_a\equiv V_4(\bar\rho,H_a)
 =2\pi^2\int_0^{\ell_{w,a}} r^3(\ell)\,d\ell 
 =2\pi^2\int_0^{\bar\rho}
       \frac{r^3\,dr}{\sqrt{1-H_a^2r^2}} .
 \label{capSM:volume}
\end{equation}
Setting $u=\cos(H_a\ell)=\sqrt{1-H_a^2r^2}$ gives $r\,dr=-u\,du/H_a^2$ and hence
\begin{equation}
 V_a=\frac{2\pi^2}{H_a^4}\int_{C_a}^{1}(1-u^2)\,du 
    =\frac{2\pi^2}{3H_a^4}(2+C_a)(1-C_a)^2 .
 \label{capSM:volumeclosed}
\end{equation}
Using $1-C_a=H_a^2\bar\rho^2/(1+C_a)$ removes the apparent singularity in the flat limit,
\begin{equation}
 V_a=\frac{2\pi^2\bar\rho^4}{3}\frac{2+C_a}{(1+C_a)^2}
 \ \xrightarrow{H_a\to0}\
 V_4^{\rm flat}=\frac{\pi^2}{2}\bar\rho^4 .
 \label{capSM:flatvol}
\end{equation}
At the opposite endpoint, $\theta_a=\pi/2$, the slice has maximal area. Its first area variation vanishes ($K_a=0$), and $V_a=4\pi^2/(3H_a^4)$ is half the volume of the four-sphere.

\section{The boundary term in the flat-space limit} \label{app:boundar term_flat space limit}
For a membrane of tension $T$, the action difference at fixed wall radius is
\begin{equation}
 B=T A_3+I_i-I_O,\qquad A_3=2\pi^2\bar\rho^3 .
 \label{capSM:bounce}
\end{equation}
The common exterior cancels. To keep track of which terms are gravitational, write the Euclidean action of a cap $\mathcal C_a$ before imposing Einstein's equation,
\begin{equation}
 I_a=\int_{\mathcal C_a}\!d^4x\,\sqrt g
 \left(\Lambda_a-\frac{m_{\rm pl}^2}{2}\mathcal R\right) 
 -m_{\rm pl}^2\int_{\partial\mathcal C_a}\!d^3y\,\sqrt{\hat{g}} \,K_a .
 \label{capSM:action}
\end{equation}
The Gibbons--Hawking--York (GHY) term cancels the normal derivatives of the metric variation in the Einstein--Hilbert action when the induced metric is held fixed~\cite{York:1972sj,Gibbons:1976ue}. We have already eliminated the four-form in the chosen flux sector on each side. Its boundary condition is separate from the gravitational one.

Although the full instanton is compact, each piece has a boundary at the cut. We take both normals to point out of their respective caps. In particular, $K_O$ refers to the \textit{removed} parent cap. The retained exterior has the opposite normal and contributes $-K_O$ to the sum of outward curvatures. A smooth parent has $K_O-K_O=0$ at the cut, whereas the bounce has $K_i-K_O$. This accounts for the curvature localized at the thin wall, which should be counted only once.

\medskip\noindent\textit{What survives the limit.}
Let $\Delta\Lambda=\Lambda_O-\Lambda_i>0$. We take $m_{\rm pl}\to\infty$ at fixed $\Lambda_i,\Lambda_O,T$ and common areal radius $\bar\rho$. Expanding Eq.~\eqref{capSM:wall} gives
\begin{equation*}
 K_a=\frac{3}{\bar\rho}
 -\frac{\Lambda_a\bar\rho}{2m_{\rm pl}^2}
 +\mathcal O(H_a^4\bar\rho^3).
\end{equation*}
The leading term is common to both caps. To isolate the difference exactly, we rationalize the square roots and find
\begin{equation}
 K_i-K_O
 =\frac{3}{\bar\rho}\frac{C_i^2-C_O^2}{C_i+C_O} 
 =\frac{3\bar\rho(H_O^2-H_i^2)}{C_i+C_O}
 =\frac{\Delta\Lambda\,\bar\rho}{m_{\rm pl}^2(C_i+C_O)} .
 \label{capSM:diff}
\end{equation}
The coefficient of the GHY term precisely compensates this $m_{\rm pl}^{-2}$ suppression. Since $A_3\bar\rho=4V_4^{\rm flat}$, the boundary contribution to $I_i-I_O$ is
\begin{equation}
 B_{\rm GHY}=-m_{\rm pl}^2 A_3(K_i-K_O) 
 =-\frac{4\Delta\Lambda V_4^{\rm flat}}{C_i+C_O}
 \ \longrightarrow\ -2\Delta\Lambda V_4^{\rm flat} .
 \label{capSM:ghy}
\end{equation}
This identity holds at any common radius on the chosen branch, before one imposes the wall equation of motion. Setting $C_i=C_O=1$ in $K_i-K_O$ at the outset would discard the entire finite difference.

\medskip\noindent\textit{How gravity decouples.}
In each smooth cap the Einstein equation gives $\mathcal R_a=12H_a^2=4\Lambda_a/m_{\rm pl}^2$. Consequently the bulk action used in the main text is already a sum of two contributions,
\begin{equation}
 I_a^{\rm bulk}
 =\underbrace{\Lambda_a V_a}_{\rm vacuum}
  +\underbrace{(-2\Lambda_a V_a)}_{\text{Einstein--Hilbert}}
 =-\Lambda_a V_a .
 \label{capSM:bulk}
\end{equation}
Even as $\mathcal R_a\to0$, the product $m_{\rm pl}^2\mathcal R_a$ stays finite. Subtracting the parent cap from the daughter cap and using $V_i,V_O\to V_4^{\rm flat}$ gives
\begin{equation}
 \begin{aligned}
 B_{\rm vac}&=\Lambda_i V_i-\Lambda_O V_O
    &&\to -\Delta\Lambda V_4^{\rm flat},\\
 B_{\rm EH}&=-2(\Lambda_i V_i-\Lambda_O V_O)
    &&\to +2\Delta\Lambda V_4^{\rm flat},\\
 B_{\rm GHY}&=-m_{\rm pl}^2 A_3(K_i-K_O)
    &&\to -2\Delta\Lambda V_4^{\rm flat}.
 \end{aligned}
 \label{capSM:cancel}
\end{equation}
Thus $B_{\rm EH}+B_{\rm GHY}\to0$. The boundary term cancels the leading gravitational bulk contribution, leaving just the cost of creating the membrane and the gain in vacuum energy,
\begin{equation}
 B_{\rm flat}=2\pi^2 T\bar\rho^3
 -\frac{\pi^2}{2}\Delta\Lambda\,\bar\rho^4 .
 \label{capSM:flat}
\end{equation}
Extremizing in $\bar\rho$ now gives the familiar
$\bar\rho_{\rm flat}=3T/\Delta\Lambda$.

\medskip\noindent\textit{A check at fixed boundary geometry.}
Combining Eqs.~\eqref{capSM:wall} and \eqref{capSM:volumeclosed} in the on-shell cap action gives
\begin{equation}
 I_a=-\Lambda_a V_a-m_{\rm pl}^2 K_a A_3
 =\frac{4\pi^2m_{\rm pl}^2}{H_a^2}(C_a^3-1).
 \label{capSM:exact}
\end{equation}
Regard $\Lambda$ as a continuous parameter of this family of caps, even when physical fluxes are discrete. Holding $\bar\rho$ fixed keeps $\hat{g}_{AB}$ unchanged. The GHY term then ensures that the implicit variation of the metric drops out by stationarity. Only the explicit $\Lambda$ in Eq.~\eqref{capSM:action} contributes, giving
\begin{equation}
 \left.\frac{\partial I}{\partial\Lambda}\right|_{\bar\rho}
 =V_4(\bar\rho,H(\Lambda)),\qquad
 H(\Lambda)^2=\frac{\Lambda}{3m_{\rm pl}^2}.
 \label{capSM:response}
\end{equation}
Integrating from $\Lambda_O$ down to $\Lambda_i$ gives
\begin{equation}
 I_i-I_O=-\int_{\Lambda_i}^{\Lambda_O}
 V_4(\bar\rho,H(\Lambda))\,d\Lambda .
 \label{capSM:integral}
\end{equation}
The volume is positive for every $\Lambda$ in the interval and tends uniformly to $V_4^{\rm flat}$. This recovers both the sign and the coefficient of the volume term in Eq.~\eqref{capSM:flat}.

%%%%%%%%%%%%%%%%%%%%%%%%%
%%%%%%%%%%%%%%%%%%%%%%%%%

\section{The Israel junction condition and the bubble radius} \label{app:junction condition}

The preceding calculation compares caps at a prescribed boundary radius. We now hold the vacuum energies and the membrane tension fixed and determine the radius at which the two regions can be joined. The induced metric $\hat{g}_{AB}$ is continuous across the membrane. Its normal derivative jumps, producing a delta function in the spacetime curvature.

To compare the two sides, choose a single unit normal pointing from the daughter region $i$ into the parent exterior $O$, and define $[X]\equiv X_O-X_i$. This normal points out of the inserted daughter cap and, in the original parent geometry, out of the \textit{removed} parent cap. Thus Eqs.~\eqref{capSM:trace} and~\eqref{capSM:wall} give
\begin{equation}
 K^{(a)}_{AB}=\frac{K_a}{3} \hat{g}_{AB},\qquad
 K_a=\frac{3C_a}{\bar\rho}
 =3\sqrt{\frac{1}{\bar\rho^2}-H_a^2},
 \qquad a=i,O .
 \label{eq:K4d}
\end{equation}
The Israel junction condition fixes the jump in extrinsic curvature in terms of the membrane stress tensor~\cite{Brown:1988kg,Israel:1966rt}. For pure tension it reads $[K_{AB}-K \hat{g}_{AB}]=(T/m_{\rm pl}^2) \hat{g}_{AB}$. Substituting Eq.~\eqref{eq:K4d} gives
\begin{equation}
 \frac{C_i-C_O}{\bar\rho}
 =\sqrt{\frac{1}{\bar\rho^2}-H_i^2}
  -\sqrt{\frac{1}{\bar\rho^2}-H_O^2}
 =\frac{T}{2m_{\rm pl}^2}.
 \label{eq:Israel}
\end{equation}
For a trial radius $\rho$, write $C_a(\rho)=\sqrt{1-H_a^2\rho^2}$. Differentiating the cap and bounce actions in
Eqs.~\eqref{capSM:exact} and~\eqref{capSM:bounce} yields
\begin{equation}
 \frac{dI_a}{d\rho}=-12\pi^2m_{\rm pl}^2\rho C_a(\rho),\qquad
 \frac{dB}{d\rho}=6\pi^2\rho\!
 \left[T\rho-2m_{\rm pl}^2\bigl(C_i(\rho)-C_O(\rho)\bigr)\right].
 \label{capSM:radial}
\end{equation}
For $\bar\rho>0$, the stationarity condition $B'(\bar\rho)=0$ is precisely Eq.~\eqref{eq:Israel}.

\medskip\noindent\textit{Nucleation radius.}
Equation~\eqref{eq:Israel} fixes the difference of the two radial slopes. Their sum follows from $C_i^2-C_O^2=(H_O^2-H_i^2)\bar\rho^2 =\Delta\Lambda\,\bar\rho^2/(3m_{\rm pl}^2)$. Hence
\begin{equation}
 \frac{C_i+C_O}{\bar\rho}=\frac{2\Delta\Lambda}{3T},
 \qquad
 \frac{C_i}{\bar\rho}=\frac{\Delta\Lambda}{3T}+\frac{T}{4m_{\rm pl}^2},
 \qquad
 \frac{C_O}{\bar\rho}=\frac{\Delta\Lambda}{3T}-\frac{T}{4m_{\rm pl}^2}.
 \label{capSM:slopes}
\end{equation}
The first relation expresses the force balance on the wall,
\begin{equation*}
 \Delta\Lambda=T\,\frac{K_i+K_O}{2}.
\end{equation*}
The pressure difference balances the tension times the average of the two curvature traces. In flat space both traces approach $3/\bar\rho$, giving $\bar\rho_{\rm flat}=3T/\Delta\Lambda$.

Using $C_a^2=1-H_a^2\bar\rho^2$ gives
\begin{equation}
 \frac{1}{\bar\rho^2}
 =H_O^2+\left(\frac{\Delta\Lambda}{3T}-\frac{T}{4m_{\rm pl}^2}\right)^2
 =H_i^2+\left(\frac{\Delta\Lambda}{3T}+\frac{T}{4m_{\rm pl}^2}\right)^2 ,
 \label{eq:Ridentity}
\end{equation}
or, equivalently,
\begin{equation}
 \bar\rho=
 \frac{12T}{\sqrt{16(\Delta\Lambda)^2
 +24T^2(\Lambda_O+\Lambda_i)/m_{\rm pl}^2
 +9T^4/m_{\rm pl}^4}} .
 \label{eq:Rexact}
\end{equation}

\noindent\textit{Choice of caps and relevant scales.}
The unsquared relation for $C_O$ in Eq.~\eqref{capSM:slopes} retains information lost in Eq.~\eqref{eq:Ridentity}. The removed parent cap is smaller than a hemisphere when $C_O>0$, or $\Delta\Lambda>3T^2/(4m_{\rm pl}^2)$. On this branch $\bar\rho<H_O^{-1}$ at nucleation. At $\Delta\Lambda=3T^2/(4m_{\rm pl}^2)$ the wall lies on the parent equator and $\bar\rho=H_O^{-1}$. Below this threshold the parent cap would extend beyond the equator, requiring the opposite sign for its radial slope.

To identify the scales that set the radius, we rewrite Eq.~\eqref{eq:Rexact} as
\begin{equation}
 \frac{1}{\bar\rho^2}
 =\underbrace{\left(\frac{\Delta\Lambda}{3T}\right)^2}_{\text{flat-space pressure balance}}
 +\underbrace{\frac{H_O^2+H_i^2}{2}}_{\text{background curvature}}
 +\underbrace{\left(\frac{T}{4m_{\rm pl}^2}\right)^2}_{\text{membrane self-gravity}} .
 \label{capSM:scales}
\end{equation}
In the parameter range considered here we assume $\Delta\Lambda\gg 3T^2/(4m_{\rm pl}^2)$. This suppresses the last term relative to the first, while the curvature term can still be important. For $\Delta\Lambda/(3T)\gg H_O$ the radius approaches its flat-space value. In the opposite regime, $\Delta\Lambda/(3T)\ll H_O$, Eq.~\eqref{eq:Ridentity} gives $\bar\rho\simeq H_O^{-1}$.

\medskip\noindent\textit{Action at the stationary radius.}
Equations~\eqref{eq:K4d} and~\eqref{eq:Israel} imply $-m_{\rm pl}^2(K_i-K_O)A_3=-3T A_3/2$ exactly, independently of the hierarchy above. Adding the membrane action $T A_3$ gives
\begin{equation}
 B=-\frac{T}{2}A_3(\bar\rho)
 +\Lambda_O V_4(\bar\rho,H_O)-\Lambda_i V_4(\bar\rho,H_i).
 \label{eq:Bon}
\end{equation}
The negative coefficient of $A_3$ includes the gravitational boundary contribution. Since Eq.~\eqref{eq:Bon} already uses the wall equation of motion, the radius must be determined by extremizing Eq.~\eqref{capSM:bounce} before making this substitution. To make positivity explicit, rewrite Eq.~\eqref{capSM:exact} as $I_a=-4\pi^2m_{\rm pl}^2\bar\rho^2[C_a+1/(1+C_a)]$. Inserting this into Eq.~\eqref{capSM:bounce} and using Eq.~\eqref{eq:Israel} yields
\begin{equation}
 B=\frac{T A_3(\bar\rho)}{(1+C_i)(1+C_O)}
 \ \xrightarrow{m_{\rm pl}\to\infty}\
 \frac{T A_3(\bar\rho_{\rm flat})}{4}
 =\frac{27\pi^2 T^4}{2(\Delta\Lambda)^3}.
 \label{capSM:positive}
\end{equation}

%%%%%%%%%%%%%%%%%%%%%%%%%
%%%%%%%%%%%%%%%%%%%%%%%%%

\section{Approximated expression of the bounce action in parametric limits } \label{app:approx_B}

\subsection{The vacuum-energy drop 
\texorpdfstring{$\Lambda^O_{\rm eff} - \Lambda^i_{\rm eff}$}{Lambda eff (O) - Lambda eff (i)}
dominates}\label{sec:VacenergyDominate}

Here we consider the limit 
$ \Lambda^O_{\rm eff} - \Lambda^i_{\rm eff} \gg 3 T H_O \gg 3 T^2/4m_{\rm pl}^2$, 
in which the vacuum energy drop dominates both the
background curvature correction and the gravitational self-interaction of the membrane. 
From Eq.~\eqref{eq:Ridentity} and Eq.~\eqref{eq:Rexact}, one can directly obtain
\begin{equation}
\bar{\rho}\simeq \frac{3T}{\Lambda^O_{\rm eff} - \Lambda^i_{\rm eff}}.
\label{eq:RColeman}
\end{equation}
In this limit, $H_a\bar{\rho}\ll 1$, so the volume elements $V_4$ in \eqref{eq:fourVolume} can be expanded as
\begin{equation}
\begin{aligned}
V_4(\bar \rho, H_a)
&=
\frac{2 \pi^2}{3 H_a^4}   
\left(3 - \frac{1}{2} H_a^2 \bar{\rho}^2\right)
\left(\frac{1}{2} H_a^2 \bar{\rho}^2 + \frac{1}{8} H_a^4 \bar{\rho}^4
\right)^2 \\
&=
\frac{\pi^2}{2} \bar{\rho}^4
+ \frac{\pi^2}{6} H_a^2\bar{\rho}^6
+\mathcal{O}(H_a^4 \bar{\rho}^8).
\end{aligned}
\label{eq:Vsmall}
\end{equation}
Substituting Eq.~\eqref{eq:Vsmall} into Eq.~\eqref{eq:Bon}, we have 
\begin{equation}
B(\bar \rho) \simeq 
- \pi^2 T \bar{\rho}^3 + 
\frac{\pi^2}{2}
\bar{\rho}^4
(\Lambda^O_{\rm eff} - \Lambda^i_{\rm eff})
=
\frac{27\pi^2T^4}{2 
(\Lambda^O_{\rm eff} - \Lambda^i_{\rm eff})^3}.
\label{eq:BColeman}
\end{equation}
From the above equation, we can find that the bounce action is inversely proportional to the cube of vacuum energy density drop across the membrane, $\Lambda^O_{\rm eff} - \Lambda^i_{\rm eff}$.
This result agrees with that obtained in the Coleman--De Luccia analysis~\cite{Coleman:1980aw}, where the decay from a de Sitter false vacuum to a flat vacuum was considered. 
The physical reason is standard, 
when the wall tension and the volume energy gain balance at a radius much smaller than the de Sitter radius, 
the background curvature is dynamically irrelevant.

\subsection{Inflationary potential dominated}
\label{sec:Infdominate}

The crossover from the previous regime occurs when the near flat spacetime estimate $3T/(\Lambda^O_{\rm eff} - \Lambda^i_{\rm eff})$ is no longer much smaller than the inflationary Hubble radius. 
The de Sitter geometry then prevents the Euclidean bubble from growing as $1/(\Lambda^O_{\rm eff} - \Lambda^i_{\rm eff})$. Instead, the bubble radius approaches the equator of the four sphere. 
Consequently, the leading bounce action is controlled by the wall tension and the Hubble volume rather than by an inverse power of the energy drop.

We now assume that the inflationary background contribution to the CC is much larger than
the vacuum energy drop during a single membrane nucleation step,
\begin{equation}
\Lambda^O_{\rm eff} - \Lambda^i_{\rm eff}
 = \delta  \Lambda^O_{\rm eff} - \delta \Lambda^i_{\rm eff}
 \ll \Lambda_{\rm inf}
\label{eq:dSass}
\end{equation}
Near the electroweak vacuum, where $v^2 - v^2_{\rm ew} \ll M_0^2/\lambda$, 
Eq.~\eqref{eq:Lambdaeff} together with Eq.~\eqref{eq:rationR2} gives $\delta \Lambda^i_{\rm eff}/\delta \Lambda^O_{\rm eff} \simeq R \ll 1$.
This implies that $\Lambda^O_{\rm eff} \simeq \Lambda^i_{\rm eff} \simeq \Lambda_{\rm inf}$ with Hubble parameter determined by the inflation potential, 
\begin{equation}
    H^2_{i,O} \simeq \frac{\Lambda_{\rm inf}}{3 m_{\rm pl}^2} \equiv H^2_{\rm inf}
\end{equation}
For large value of $T$ and $H_{\rm inf}$, we further have
\begin{equation}
\frac{3T^2}{4 m_{\rm pl}^2}\ll \Lambda^O_{\rm eff} -\Lambda^i_{\rm eff} \ll 3 T H_{\rm inf}
\end{equation}
It is useful to define the two dimensionless ratios
\begin{equation}
x \equiv \frac{\Lambda^O_{\rm eff} -\Lambda^i_{\rm eff}}{3 T H_{\rm inf}},
\qquad
y \equiv \frac{T}{4m_{\rm pl}^2 H_{\rm inf}},
\qquad \text{with}\quad  y<x\ll 1.
\label{eq:xydef}
\end{equation}
In terms of these variables, the membrane radius Eq.~\eqref{eq:Ridentity} becomes
\begin{equation}
\bar{\rho}
=
\frac{1}{H_{\rm inf} \sqrt{1+(x-y)^2}}
=H_{\rm inf}^{-1}
\Bigl[1+\mathcal{O}
\left((x-y)^2 \right)\Bigr]^{-1/2},
\label{eq:Rhubble}
\end{equation}
Thus, the bubble radius is close to the Hubble scale throughout this regime. 
The relevant volume element can consequently be expanded about the equator of the de Sitter space with $\bar \rho = H_{\rm inf}^{-1}$. 

Recalling from Eq.~\eqref{eq:fourVolume} that
\begin{equation}
\begin{aligned}
V_4(\bar{\rho},H_a)
&=
\frac{2\pi^2}{3 H_a^4}
(2 +[1 - H_a^2 \bar{\rho}^2]^{1/2})
\left(1 - [1 - H_a^2 \bar{\rho}^2]^{1/2}\right)^2\\
&=
\frac{2\pi^2}{3 H_a^4}
\left(2 - 3 [1 - H_a^2 \bar{\rho}^2]^{1/2} 
+ [1 - H_a^2 \bar{\rho}^2]^{3/2}\right).
\end{aligned}
\end{equation}
Eq.~\eqref{eq:Ridentity} then gives
\begin{equation}
[1 - H_O^2 \bar{\rho}^2]^{1/2}
= x-y + 
\mathcal{O} \left((x - y)^3\right),
\qquad
[1 - H_i^2 \bar{\rho}^2]^{1/2}
=
x+y+\mathcal{O}
\left((x + y)^3\right).
\label{eq:us}
\end{equation}
therefore
\begin{equation}
\begin{aligned}
     \Lambda^O_{\rm eff} V_4(\bar{\rho},H_O) 
     &= 
     \frac{6 \pi^2 m_{\rm pl}^4}{\Lambda^O_{\rm eff}}
     (2 - 3 x + 3 y + \cdots)\\
      \Lambda^i_{\rm eff} V_4(\bar{\rho},H_i) 
     &= 
     \frac{6 \pi^2 m_{\rm pl}^4}{\Lambda^i_{\rm eff}}
     (2 - 3 x - 3 y + \cdots)
\end{aligned}
\end{equation}
where the ellipses denote terms of higher order in the small parameters $x$ and $y$.
Keeping only the leading and first order
terms in the small parameters $x$ and $y$, the difference between the two volume terms is
\begin{align}
\Lambda_{\rm eff}^O
\,V_4(\bar{\rho},H_O)-
\Lambda_{\rm eff}^i
\,V_4(\bar{\rho},H_i)
&
\simeq
-\frac{12 \pi^2 m_{\rm pl}^4}{
\Lambda_{\rm inf}^2}\,
(\Lambda_{\rm eff}^O - \Lambda_{\rm eff}^i)
+
\frac{36 \pi^2 m_{\rm pl}^4}{\Lambda_{\rm inf}}
\,y\\
&=-\frac{4\pi^2}{3}
\frac{(\Lambda_{\rm eff}^O - \Lambda_{\rm eff}^i)}{H_{\rm inf}^4}
+\frac{3 \pi^2 T}{H_{\rm inf}^3}.
\label{eq:volumedS}
\end{align}
To the same order of expansion, the area term becomes
\begin{equation}
-\frac{T}{2} A_3(\bar{\rho})
\simeq
-\pi^2\frac{T}{H_{\rm inf}^3}.
\label{eq:areadS}
\end{equation}
Combining the volume and area contributions gives
\begin{equation}
B \simeq
\frac{2 \pi^2 T}{H_{\rm inf}^3}
- \frac{4\pi^2}{3}
\frac{(\Lambda_{\rm eff}^O - \Lambda_{\rm eff}^i)}{H_{\rm inf}^4}.
\label{eq:BdSfull}
\end{equation}
since $\Lambda_{\rm eff}^O - \Lambda_{\rm eff}^i \ll 3T H_{\rm inf}$, the first term dominates and we obtain
\begin{equation}
B \simeq \frac{2\pi^2T}{H_{\rm inf}^3}
=\frac{6 \sqrt{3} \pi^2 m_{\rm pl}^3T}{\Lambda_{\rm inf}^{3/2}}.
\label{eq:BdS}
\end{equation}
Therefore, at fixed $H_{\rm inf}$, the bounce action increases linearly with the membrane tension $T$. 
This is because the vacuum energy can no longer compensate for the energy cost of membrane nucleation, 
thereby making the nucleation process increasingly suppressed.

\subsection{Close to flat space limit}

If the vacuum energy drop per step and the net cosmological constant are both small, such that
$\Lambda_{\rm eff}^O - \Lambda_{\rm eff}^i 
\sim 3 T H_O
\ll 3 T^2/4 m_{\rm pl}^2$.
In this case, the spacetime is nearly flat, and the bounce action is approximately $B \simeq 
24 \pi^2 m_{\rm pl}^4/\Lambda^O_{\rm eff}$. 
This regime is not relevant for the present analysis, 
since the corresponding vacuum is already extremely long-lived, 
and we will not discuss its detailed derivation here.

\section{Comparison between low- and high-scale inflation}

The analytic results derived above determine the parametric dependence of the bounce action, 
but for phenomenological applications it is useful to translate them into characteristic lifetimes of the vacuum bubble and percolation parameters. 
Recalling the nucleation rate per unit physical four-volume as $\Gamma \propto \mathcal{A} e^{-B}$, 
the lifetime of the vacuum in de Sitter space can be estimated as
\begin{equation}
\tau = \frac{3 H_{O}^3}{4\pi \mathcal{A}} e^{B}
\sim \frac{3 H_{O}^3}{4\pi \bar \rho^{-4}} e^{B},
\label{eq:BenchInf}
\end{equation}
while the parameter $\epsilon$, which characterizes whether the nucleated bubbles can percolate, is given by
\begin{equation}
\epsilon \sim \frac{\Gamma}{H_{O}^4} \sim 
\frac{\bar \rho^{-4}}{H_O^4} e^{-B},   
\end{equation}
Efficient percolation requires $\epsilon \gtrsim 0.24$~\cite{Kirkpatrick:1973ni,Guth:1982pn}, whereas $\epsilon \ll 1$ signals an exponentially long-lived vacuum. 
Note here that in the inflation vacuum energy dominated regime, where $\Lambda^O_{\rm eff}\simeq \Lambda^i_{\rm eff}\simeq \Lambda_{\rm inf}$, 
it is more convenient to replace the Hubble scales in the above expressions by $H_{\rm inf}$. 
For both tables below we take $M_0=v_0=4 \times 10^{14}\,{\rm GeV}$ and $R=10^{-6}$.

\subsection{Low-scale scenario}
\label{sec:LowscaleS}

Consider a low scale inflation with
$\Lambda_{\rm inf} \simeq (1 {\rm TeV})^4$ , together with a small membrane tension.
The corresponding Hubble scale is $H_{\rm inf} = \sqrt{\Lambda_{\rm inf}/(3 m_{\rm pl}^2)} \simeq 2.4 \times 10^{-13}\,$GeV, 
As representative examples, we take the membrane tension to be around the electroweak scale, $T = (10^2 {\rm GeV})^3$, and an even smaller value, $T = (1 {\rm GeV})^3$. 
As shown in Table.~\ref{tab:LowScaleBench}, during the last few steps before the system settles into the final stable vacuum, 
the bounce action remains smaller than unity, implying short vacuum lifetimes, while $\epsilon \gg 1$, indicating that bubble percolate efficiently.
Since $\delta \Lambda^O_{\rm eff} - \delta \Lambda^i_{\rm eff} \gg 3 T H_{\rm inf}$, 
the nucleation lies in the regime discussed in Sec.~\ref{sec:VacenergyDominate}. 
Because the bounce action scales as $B \propto T^4/(\delta \Lambda^O_{\rm eff} - \delta \Lambda^i_{\rm eff} )^3$,
the exponent increases rapidly from one step to the next by a factor of $1/R^3$ and eventually reaches $B \gg 1$ at the last nucleation step. 
One also finds that the Higgs vev in the final vacuum is
$v_f = v_{\rm ew} + 3.2 \times 10^{-34}\,$GeV for the $T = (1 {\rm GeV})^3$ case,
which approaches the electroweak value $v_{\rm ew}$ with very high precision.

\begin{table}[H]
    \centering
    \small
    \begin{threeparttable}
    \caption{Low-scale inflation with $\Lambda_{\rm inf} \simeq (1 {\rm TeV})^4$.}
    \label{tab:LowScaleBench}
    \setlength{\tabcolsep}{9pt}
    \renewcommand{\arraystretch}{1.12}
    \begin{tabular}{@{}ccccc@{}}
    \toprule
    $(\Lambda^O_{\rm eff} - \Lambda^i_{\rm eff})^{1/4}$\,[GeV] & $B$ & $\log_{10}(\tau$/yr) & $\epsilon$ & $v_{n+1} - v_{\rm ew}\,[{\rm GeV}]$\\
    \midrule
    \multicolumn{4}{@{}l}{ $T = (1 \,{\rm GeV})^3$ }\\
    \cmidrule(lr){1-5}
    $4.38\times 10^{2}$ & $2.70\times 10^{-30}$ & $-110.5$ & $10^{91}$ & $3.25\times 10^{-28}$ \\
    $13.8$ & $2.70\times 10^{-12}$ & $-86.5$ & $10^{67}$ & $3.25\times 10^{-34}$ \\
    $0.438$ & $2.70\times 10^{6}$ & $1.17\times 10^{6}$ & $0$ & $3.25\times 10^{-40}$ \\
    \addlinespace[3pt]
    \midrule
    \multicolumn{4}{@{}l}{ $T = (10^{2}\,{\rm GeV})^3$} \\
    \cmidrule(lr){1-5}
    $1.38\times 10^{4}$ & $2.70\times 10^{-24}$ & $-103.7$ & $10^{82}$ & $3.25\times 10^{-22}$ \\
    $4.38\times 10^{2}$ & $2.70\times 10^{-6}$ & $-86.5$ & $10^{67}$ & $3.25\times 10^{-28}$ \\
    $13.8$ & $2.70\times 10^{12}$ & $1.17\times 10^{12}$ & $0$ & $3.25\times 10^{-34}$ \\
    \bottomrule
    \end{tabular}
    \end{threeparttable}
\end{table}

\subsection{High-scale inflation}

Following the main text, we consider a high scale inflationary background with 
$H_{\rm inf}=10^{6}\,{\rm GeV}$. 
Table~\ref{tab:HighScaleBench} summarizes the results for $T=(10^7\,{\rm GeV})^3$ and $(10^{10}\,{\rm GeV})^3$.
For $T=(10^7\,{\rm GeV})^3$, the nucleation process remains unsuppressed and the stable vacuum appears until the Higgs vev is already close to the $v_{\rm ew}$. 
By contrast, for $T=(10^{10}\,{\rm GeV})^3$, 
the nucleation process freezes out at an earlier stage,  
with the vacuum stables before reaching the electroweak vacuum.

\begin{table}[H]
    \centering
    \small
    \begin{threeparttable}
    \caption{High-scale inflation with $H_{\rm inf} = 10^6\,$GeV.}
    \label{tab:HighScaleBench}
    \setlength{\tabcolsep}{10pt}
    \renewcommand{\arraystretch}{1.12}
    \begin{tabular}{@{}ccccc@{}}
    \toprule
    $(\Lambda^O_{\rm eff} - \Lambda^i_{\rm eff})^{1/4}$\,[GeV] & $B$ & $\log_{10}(\tau$/yr) & $\epsilon$ & $v_{n+1} - v_{\rm ew}\,[{\rm GeV}]$ \\
    \midrule
    \multicolumn{4}{@{}l}{$T=(10^{7}\,{\rm GeV})^3$} \\
    \cmidrule(lr){1-5}
    $4.38\times 10^{8}$ & $2.70\times 10^{-18}$ & $-66.7$ & $10^{28}$ & $3.25\times 10^{-4}$ \\
    $1.38\times 10^{7}$ & $2.68$ & $-41.5$ & $10^{3}$ & $3.25\times 10^{-10}$ \\
    $4.38\times 10^{5}$ & $1.97\times 10^{4}$ & $8534.1$ & $0$ & $3.25\times 10^{-16}$ \\
    \addlinespace[3pt]
    \midrule
    \multicolumn{4}{@{}l}{$T=(10^{10}\,{\rm GeV})^3$} \\
    \cmidrule(lr){1-5}
    $4.38\times 10^{11}$ & $2.70\times 10^{-18}$ & $-78.7$ & $10^{40}$ & $4.00\times 10^{5}$ \\
    $1.38\times 10^{10}$ & $2.70$ & $-53.5$ & $10^{15}$ & $2.23\times 10^{2}$ \\
    $4.38\times 10^{8}$ & $1.93\times 10^{13}$ & $8.36\times 10^{12}$ & $0$ & $3.25\times 10^{-4}$ \\
    \bottomrule
    \end{tabular}
    \end{threeparttable}
\end{table}

\end{document}